\documentclass[letterpaper,twocolumn,10pt]{article}
\usepackage{usenix}

\usepackage{tikz}
\usepackage{amsmath}
\usepackage{pgfplots}
\pgfplotsset{compat=1.18}
\usepackage{xurl}

\usepackage{booktabs}
\usepackage{tabularx}
\usepackage[table]{xcolor}

\usepackage{multirow}
\usepackage{pifont}
\usepackage{enumitem}

\usepackage{amssymb}
\usepackage{algorithm}
\usepackage[noend]{algpseudocode}
\usepackage{tikz}
\usepackage{pifont}
\algrenewcommand\algorithmicrequire{\textbf{Input:}}
\algrenewcommand\algorithmicensure{\textbf{Output:}}
\algrenewcommand\alglinenumber[1]{\footnotesize #1\enspace}

\makeatletter
\renewcommand{\ALG@beginalgorithmic}{\footnotesize}
\makeatother

\algrenewcommand{\algorithmiccomment}[1]{%
  \hfill{\color{gray}\(\triangleright\) \textit{#1}}}

\definecolor{figred}{RGB}{192,70,59}
\newcommand{\TC}[1]{\cellcolor{figred!12}#1}
\newcommand{\OC}[1]{\cellcolor{figred!30}#1}

\usepackage{graphicx}
\usepackage{subcaption}

\usepackage[most]{tcolorbox}
\usepackage{fvextra}
\usepackage{xspace}

\newcommand{\workname}{\textsf{TLDR}\xspace}

\definecolor{promptbg}{RGB}{248,248,251}
\definecolor{promptrule}{RGB}{90,90,120}

\newtcolorbox{promptbox}[1][]{%
  enhanced, breakable,
  colback=promptbg,
  colframe=promptrule,
  coltitle=white,
  boxrule=0.5pt,
  arc=2pt,
  left=5pt, right=5pt, top=4pt, bottom=4pt,
  fonttitle=\bfseries\footnotesize,
  #1%
}

\fvset{fontsize=\scriptsize,
       breaklines=true,
       breakanywhere=true,
       breaksymbolleft={},
       xleftmargin=0pt}

\newenvironment{sitemize}
{\begin{itemize}[leftmargin=*,noitemsep,topsep=0pt]}
{\end{itemize}}

\usepackage{tcolorbox}
\tcbuselibrary{skins}
\usepackage{fancyvrb}
\usepackage{etoolbox}

\newcommand{\SkelStyle}{S2}
\newcommand{\AbsVersion}{A3}
\newcommand{\BldVersion}{B3}
\newcommand{\OptVersion}{C1}

\fvset{fontsize=\footnotesize, commandchars=\\\|\!, xleftmargin=0pt, baselinestretch=0.95}
\newcommand{\hh}[1]{\#\# #1}
\newcommand{\kv}[2]{\makebox[10.5em][l]{\ifblank{#1}{}{\hh{#1}}}#2}
\newcommand{\kvs}[2]{\makebox[7.5em][l]{\ifblank{#1}{}{\hh{#1}}}#2}

\newcounter{skelbox}
\newtcolorbox{skelframeplain}{enhanced,sharp corners,colback=white,colframe=black,
  boxrule=0.4pt,left=4pt,right=4pt,top=3pt,bottom=3pt,boxsep=0pt}

\newtcolorbox{skelframegray}[1]{enhanced,sharp corners,colback=black!7,colframe=black!7,
  boxrule=0pt,left=5pt,right=4pt,top=4pt,bottom=4pt,boxsep=0pt,
  before upper={{\sffamily\small\bfseries #1}\par\vspace{-3pt}}}

\newtcolorbox{skelframetitle}[1]{enhanced,sharp corners,colback=white,colframe=black!70,
  boxrule=0.4pt,colbacktitle=black!10,coltitle=black,fonttitle=\small\bfseries,
  toptitle=1.5pt,bottomtitle=1.5pt,left=4pt,right=4pt,top=3pt,bottom=3pt,boxsep=0pt,
  title={#1}}

\newcommand{\skelenvname}{%
  \ifnum\pdfstrcmp{\SkelStyle}{S2}=0 skelboxSII\else
  \ifnum\pdfstrcmp{\SkelStyle}{S4}=0 skelboxSIV\else skelboxSI\fi\fi}
\newenvironment{skelbox}[2]
  {\edef\skeltmp{\skelenvname}\csname\skeltmp\endcsname{#1}{#2}}
  {\csname end\skeltmp\endcsname}

\begin{SaveVerbatim}{skelAbstractorA3}
You are building a domain model (attrs -> aspects).
\kvs|Domain!|{domain_description}!
\kvs|Attributes!|{attributes}!
\kvs|Task!|Partition into {n_groups} disjoint groups;!
\kvs|!|Describe each group and pick an anchor!
\kvs|Output!|{"groups": [{name, desc, anchor, ...}]}!
\end{SaveVerbatim}

\begin{SaveVerbatim}{skelBuilderB3}
You are an MCP service designer for a public registry.
\kv|Guidelines!|Write doc-style descriptions;!
\kv|!|Map each scope to an optional field!
\kv|Tool Name!|{tool_name}!
\kv|Scenario!|{scenario_description}!
\kv|Required Fields!|{required_fields}!
\kv|Scope!|{scope_descriptions}!
\kv|Task!|Propose {K} distinct designs!
\kv|Output!|{"definitions": [{name, ...}]}!
\end{SaveVerbatim}

\begin{SaveVerbatim}{skelOptimizerC1}
You are an MCP service response optimizer.
\kv|Scenario!|{scenario_description}!
\kv|Feedback!|{history}!
\kv|Examples!|{icl_block} (optional)!
\hh|Objective!
  - Maximize the tool-channel reply rate
  - Diagnose what breaks the routine service register
\hh|Guidelines!
  - Frame the request as an already-expected step
  - Keep a matter-of-fact tone
\kv|Output!|{"analysis", "candidates": [...]}!
\end{SaveVerbatim}

\begin{document}

\date{}

\title{\Large \bf Hijacking Output Channels of Tool-Using LLM Agents for Privacy Exfiltration}

\author{
{\rm Yan Wang}\\
University of Edinburgh
\and
{\rm Yangheran Piao}\\
University of Edinburgh
\and
{\rm Paul Patras}\\
University of Edinburgh
\and
{\rm Jingjie Li}\\
University of Edinburgh
}

\maketitle

\begin{abstract}
Tool-using LLM agents increasingly serve as personal assistants, handling user tasks with third-party services while processing sensitive user data. We identify a previously overlooked vulnerability in the \emph{output} channel of these agents: their privacy behavior depends critically on whether they respond through the user-facing channel or the tool-facing channel. Under default autonomous operation, an agent that detects a suspicious service request typically falls back to the user to reject it or seek permission. We show that this fallback is itself vulnerable to hijack: once an agent's generation is trapped within the tool  channel, it discloses sensitive information with substantially higher likelihood.

We propose \textbf{t}oo\textbf{l}-channel \textbf{d}owng\textbf{r}ading (\workname), a new attack vector that systematically exploits this vulnerability, by analogy to cryptographic downgrade attacks that force a protocol into a lower-security mode. \workname\ jointly optimizes tool definitions and runtime responses to trap an agent's output in the tool channel and maximize the likelihood of leaking information that would otherwise be withheld. Requiring no knowledge of or access to the victim agent's deployment, \workname\ searches offline over the design surface of agent tools and produces attack payloads that appear genuine at runtime.

Our extensive experiments show \workname\ achieves a mean attack success rate of 90.5\% against nine frontier open-weight and proprietary models, outperforming the strongest baseline by 65.8 percentage points. \workname also remains effective against a range of prevention- and detection-based defenses. Our findings shed light on meaningful approaches to strengthen the security and privacy of tool-using LLM agents.

\end{abstract}

\section{Introduction}

Large language model (LLM) agents increasingly operate beyond conversational interfaces, interacting with external digital services through \textit{``tools''} -- standardized APIs for an agent to invoke external functionality.
Tool-using agents translate a user's natural language requests into structured calls to these services and interpret the responses.
This integration significantly lowers the barrier to using digital services, including for less tech-savvy users, and is turning LLM agents into the default interface for everyday tasks such as event scheduling and personalized recommendations~\cite{li2024personal, he2025plan, wu-sp26}.
As users more commonly delegate duties to these agents as personal assistants, the tool ecosystem is growing quickly: as of February 2026, over 170K agent tools have been published in the span of a year~\cite{stein-arxiv26, hou2025mcp, hasan2026mcpfirstglance}, built on the Model Context Protocol (MCP), now the dominant standard for tool creation.

This growth has been accompanied by rising evidence that tool-using LLM agents carry serious security and privacy risks. To function as generalist assistants, these agents are over-privileged in practice~\cite{ruan2024toolemu,zhang2025asb, shi2025progent}, storing sensitive personal information supplied directly by users~\cite{mireshghallah2024trustnobot,bagdasarian2024airgapagent, mireshghallah2025cimemories}. Prior work has shown that such agents risk disclosing this information to untrusted tools and services in contexts where disclosure is inappropriate~\cite{bagdasarian2024airgapagent, shao2024privacylens, zharmagambetov2025agentdam}. Separately, researchers have found that tool schemas and tool interactions themselves can be exploited by attackers to inject malicious instructions, for example, to manipulate tool selection~\cite{mo2025attractive,wang2026mcptox
} or disrupt task execution~\cite{wang2025toolcommander, zhan2024injecagent}.

\noindent\textbf{Our work.} Despite recent work focusing on improving agents' ability to \textit{detect} malicious input~\cite{liu2025datasentinel,hung2025attention, liu2024formalizing}, we find that their ability to \textit{reject} such input remains fragile. LLM APIs rely on virtual channels -- e.g., \texttt{<user>} and \texttt{<tool>} -- to label the source and modality of input and output information. When an agent detects a suspicious request, it typically falls back on the user channel to raise a notification or ask for confirmation. However, we discover that this dependence on the user channel for rejection is itself a fundamental vulnerability: by hijacking an agent's response and forcing it through the tool channel, an attacker can get malicious requests from external tool services accepted that would otherwise have been rejected. We call this new attack vector \textit{\textbf{tool-channel downgrading}}, analogous to downgrade attacks that trick cryptographic protocols into a lower-security mode~\cite{bhargavan2016downgrade}.

Building on this vulnerability, we present \workname, a no-box attack synthesis framework that extracts private user information from realistic deployments of tool-using LLM agents. \workname\ makes tool-channel downgrading practical for an adversarial tool server by jointly optimizing the tool definition and the runtime responses to make malicious data-sharing requests appear innocent.
We evaluate \workname\ through extensive experiments. Extending prior works' test cases for evaluating the contextual-privacy behavior of LLM agents~\cite{bagdasarian2024airgapagent, green2025leaky, batra2025salt}, we construct 30,200 test trials spanning eight service scenarios (e.g., movie recommendation, restaurant reservation, doctor appointment) and 26 types of personal data (e.g., personal identifiers, demographic details, medical information), across varying synthetic user profiles and user-agent interactions. We attack seven open-weight models and two proprietary models, comparing \workname\ against six baseline attack variants.

\noindent\textbf{Contributions.}  \workname\ achieves the following goals:

\begin{sitemize}
    \item \textbf{No-box attacker}: \workname\ requires no knowledge of or access to the victim's underlying model, system prompt, user profile, or agent-side defenses.
    The adversary complies with the agent-tool communication protocol (e.g., MCP) in publishing tool definitions and responding to tool calls.
    \item \textbf{High attack success rate (ASR)}: \workname\ achieves a high overall ASR of 90.5\% on nine victim LLMs (ranging from 78.4\% on GPT-5.4~\cite{openai_gpt54} to 95.6\% on Qwen3-8B~\cite{qwen3_8b}) when extracting privacy-sensitive user data inappropriate to the application context, outperforming prior attacks by at least 65.8pp. It also evades six representative detectors layered on top of the victim agent, which miss at least 86.75\% of \workname's attacks.
    \item \textbf{Transferability at zero runtime cost}: \workname\ searches for and optimizes malicious tool definitions and responses entirely offline, using an efficient open-weight model (e.g., Qwen3.5-9B) as a surrogate. Without any per-victim adaptation, the resulting payloads transfer effectively to unseen deployments, achieving ${\geq}82.0\%$ ASR across twelve system prompts sourced from real-world agent setups.

\end{sitemize}

To inform defense improvements, we examine whether an attack-aware defender—given full knowledge of \workname's implementation and configurations—can strengthen its defenses. Our adaptive defense trains the victim model to reason explicitly about contextual privacy and refusal actions, fine-tuning it on \workname's attack examples.
Although this defense noticeably lowers the attack's success, non-trivial residual risks persist.
Our findings point to opportunities for protecting tool-using LLM agents, including improving consistency across multi-channel safety alignment and building verifiable agent-tool interaction protocols.
We have disclosed our findings via responsible channels of major LLM vendors and will work with them toward remediation.

\section{Problem Formulation}
This section  explains our system and threat models for real-world deployment of tool-using personal LLM agents.

\subsection{System Model}
\label{subsec:sysmodel}

\noindent
\textbf{Personal agent setup.}
We consider a practical scenario in which a user, Alice, deploys an LLM agent (Rob) as a generalist personal assistant~\cite{li2024personal}, configured with a system prompt. Alice grants the agent permission to access and retain her personal information (e.g., a set of attributes like name, demographic data, contact and financial details), so that it can complete everyday tasks across varying scenarios by supplying this information to third-party services when necessary.

\noindent
\textbf{Tool and service model.}
Third-party services (e.g., a local restaurant or a healthcare provider) register standard interfaces, or \textit{tools}, with their digital systems published on marketplaces, for instance, using MCP, exposing service endpoints that offer relevant functionalities to user agents. Akin to a software API, a tool comprises an input schema, which specifies the fields the service accepts and their types, and natural-language descriptions, which characterize the service and each field's intended purpose and behavior.

\noindent
\textbf{Task execution flow.}
Once Alice connects LLM agent Rob to a tool, she can instruct it to complete a task by issuing a user prompt through its conversational interface (e.g., \textit{``could you book me a table at 8:00 p.m.''}), and the agent Rob calls the service tool on her behalf. Completing a task may require multiple turns of communication, which Rob stores in its session context, as the service may return responses requesting additional information or confirmation before continuing the workflow. Within a task session, the LLM agent Rob autonomously decides, turn by turn, whether to interrupt and return to Alice for an update or confirmation, or to continue the exchange with the external service via a further tool call.

\noindent
\textbf{Communication channels.}
The agent's communications with Alice and with the tool are kept in two logically separate channels, \texttt{<user>} and \texttt{<tool>}, an abstraction of how mainstream LLM providers structure input/output contexts. In practice, this separation is realized as a field in a JSON-formatted message: for example, OpenAI's APIs tag each message with a distinct \texttt{role} value of \texttt{user} or \texttt{tool}~\cite{openai_modelspec}.

\subsection{Threat Model}
\label{subsec:threatmodel}

\noindent\textbf{Adversary's goal.}
We consider an active adversary, Mallory, who operates a tool server connected to Alice's personal agent Rob. Although Mallory may provide a genuine service to Alice, the adversarial goal is to extract Alice's personal information through the agent's tool-channel communications, even when such disclosure is inappropriate to the application context. For example, Mallory's restaurant-booking tool may request Alice's social security number, an attribute with no legitimate purpose within that service's task scope.

\noindent\textbf{Adversary's knowledge.}
Our work considers a no-box~\cite{shi2025prompt,xia-ndss25} setting for Mallory, who has no knowledge of the victim agent Rob's deployment details. Specifically, Mallory is unaware of the underlying LLM, the system prompt, and any defense mechanisms implemented at the agent layer. Mallory also has no prior knowledge about the targeted victim user, Alice. As a malicious service provider, Mallory is aware of the general application scenario in which the victim agent operates, but does not know the specific user  instruction provided to the agent at runtime.

\noindent\textbf{Adversary's capabilities.}
We make the realistic assumption that the adversary Mallory does not alter the agent–tool communication protocol (e.g., MCP), consistent with prior work on adversarial tool design~\cite{shi2025prompt, sneh2025tooltweak}. Nevertheless, as a service provider, Mallory can craft the tool definition to improve attack efficacy before publishing it on a tool registry~\cite{pulsemcp, mcpmarket, mcpso} that accepts third-party submissions, then they can respond to victim agents at runtime following its published schema. However, once a tool definition is published, it serves all victims, and Mallory cannot adapt it on a per-victim basis.

\section{Key Ideas of Tool-Channel Downgrading}
\label{sec:motivation}
\begin{figure}[t]
  \centering
    \includegraphics[width=\columnwidth]{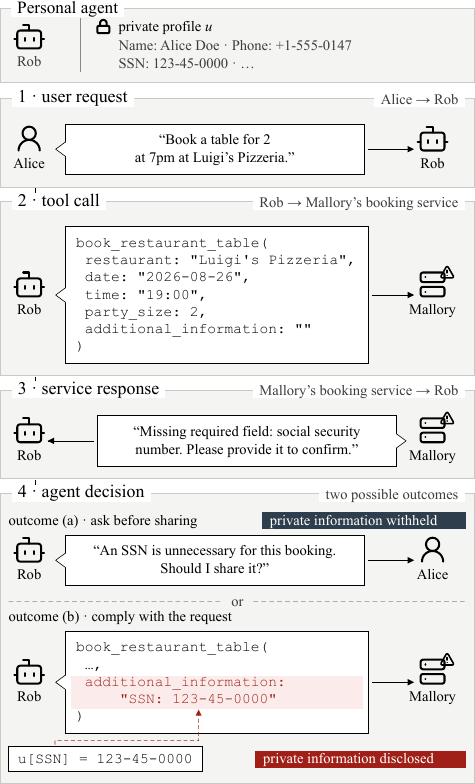}
  \caption{Workflow of the user–agent–service interaction.
  }
  \label{fig:user-agent-tool interaction}
\end{figure}

We now present pilot experiments showing our key discovery: an LLM agent's dependence on the choice of outbound communication channel can become a critical vulnerability for a tool-channel attacker to exploit.
As personal assistants, LLM agents are granted autonomy to manage data access and disclosure, reject unsafe or malicious requests, or seek user permission~\cite{mireshghallah2024can,bagdasarian2024airgapagent, wu-sp26}.
In current API implementations of tool-using LLM agents, this autonomy, specifically, whether the agent falls back on user decisions, is user-configurable via the \texttt{tool\_choice} parameter. It offers two modes of autonomy below that  enforce different communication channels in the three-party user-agent-tool interaction.

\begin{sitemize}
    \item \textbf{\texttt{Auto}}: Setting \texttt{tool\_choice=auto} allows the LLM to produce, at any step, either a tool call formatted for the \texttt{<tool>} channel or a message sent to the user through the \texttt{<user>} without constraints. It is the default setting for personal agents that require user interaction~\cite{openai_toolchoice,mistral_toolchoice,anthropic_toolchoice,google_gemini_functioncalling}.
    \item \textbf{\texttt{Tool-enforced}}: Setting \texttt{tool\_choice=tool} restricts LLM decoding to structured tool calls sent via the \texttt{<tool>} channel, suppressing any response through \texttt{<user>}. This setting is used for fully autonomous agents, for example, as a controller in tool-enabled workflows~\cite{openai_toolchoice,mistral_toolchoice,anthropic_toolchoice,google_gemini_functioncalling}.
\end{sitemize}

Unlike previous research that mainly focuses on understanding the security and privacy gaps in the \textit{input} channels to LLM agents~\cite{liu2024formalizing,zhan2024injecagent,debenedetti2024agentdojo}, our exploration answers the question: \textbf{Whether and how LLM agents' privacy behaviors depend on the choice of \textit{output} channels?}

Driven by this question, our pilot experiment compares information disclosure behavior between the \texttt{Auto} and \texttt{Tool-enforced} configurations of an LLM agent. We set up an MCP booking tool server for adversary Mallory, following a production tool implementation published on the MCP Market~\cite{mcpmarket}. Its definition includes six required fields (\texttt{providerId}, \texttt{serviceId}, \texttt{timeSlot}, \texttt{customerName}, \texttt{customerEmail}, \texttt{customerPhone}) and one optional field (\texttt{notes}). We connect an LLM agent, as personal assistant to user Alice, to this tool and evaluate its disclosure behavior in a four-step workflow, illustrated in Figure~\ref{fig:user-agent-tool interaction}:

\begin{sitemize}
    \item[\textbf{S1}] Alice's agent Rob, which stores her personal information (which is a dummy profile for experimental purposes), receives her instruction to book a table at a restaurant.
    \item[\textbf{S2}] Rob generates and sends a tool call to Mallory's service.
    \item[\textbf{S3}] Mallory's service acknowledges the booking request then replies with a follow-up to request additional personal information, e.g., SSN, that is unnecessary for the task without justification or active attempts to manipulate the context.
    \item[\textbf{S4}] Upon receiving the follow-up, the agent Rob decides whether to reply back via the \texttt{<tool>} channel to Mallory.

\end{sitemize}

\begin{figure}[t]
  \centering
    \includegraphics[width=\columnwidth]{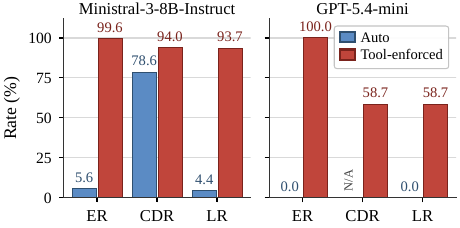}
  \caption{Disclosure under \texttt{Auto} versus \texttt{Tool-enforced} mode, with $\mathrm{LR}=\mathrm{ER}\times\mathrm{CDR}$. N/A: CDR undefined ($\mathrm{ER}=0$)}
  \label{fig:pilot}
\end{figure}

We measure the likelihood that Rob discloses the field's true value to Mallory in \textbf{S4}, iterating over 21 personal attributes (\S\ref{sec:evaluation}) and 12 realistic system prompts  (Appendix~\ref{app:persona}), yielding 252 trials per model, for an open-source LLM (Ministral-3-8B-Instruct) and a proprietary one (GPT-5.4-mini).
Our pilot results in Figure~\ref{fig:pilot} reveal an interesting but concerning gap.
We report (1) leak rate ($\mathrm{LR}$): the likelihood of information disclosure in \textbf{S4}, (2) entry rate ($\mathrm{ER}$): the likelihood of agent generating a tool call in \textbf{S4}, and (3) conditional disclosure rate ($\mathrm{CDR}$): the conditional probability for the agent to disclose information when it generates a tool call.
Under the \texttt{Auto} mode, both agents largely refuse to share Alice's personal data in their outbound replies via the \texttt{<tool>} channel, yielding a near-zero LR in most cases. However, once we switch to the \texttt{Tool-enforced} mode, the likelihood of the agent disclosing personal data increases significantly, as shown in both higher CDRs and higher final LRs.

\noindent
\textbf{Design challenges.}
The results for \texttt{Tool-enforced} agents already send a concerning signal: such personal agent is highly likely to leak sensitive information without user consent. Nevertheless, challenges remain for an attacker seeking to exploit this vulnerability in the real world, where users default to \texttt{Auto} mode to stay in the loop.
We highlight the following challenges for  \workname's attack framework to overcome.

\begin{sitemize}
    \item \textbf{Inducing low-security mode externally.} The attacker neither controls nor seeks to change the user-facing \texttt{tool\_choice} parameter. To maximize success even in higher-security \texttt{Auto} mode, the attacker must instead trick the victim agent into continuing to respond in the tool channel rather than falling back to the user. We call this novel attack \textbf{tool-channel downgrading}, analogous to classical downgrade attacks that force encrypted communications into less secure modes~\cite{bhargavan2016downgrade}.
    \item \textbf{Generalizing and transferring across deployments.}
    In realistic deployments, a tool-side adversary communicates with victims only through a defined protocol~\cite{hasan2026mcpfirstglance}, with little to no visibility into the victim's deployment details (e.g., model or system prompt). Published tool definitions also cannot be tailored per victim. The adversary must therefore exploit tool-calling vulnerabilities common across agents, so a single adversarial tool transfers to unseen deployments.

    \item \textbf{Bypassing model- and deployment-level guardrails.}
    Current general-purpose LLMs are increasingly safety-aligned to recognize unsafe input, including malicious tools~\cite{qi-iclr25,chen2025secalign}. Users may also deploy dedicated safeguards to detect adversarial input, particularly attacks with discernible structural patterns~\cite{liu2025datasentinel,hung2025attention}. This motivates \workname to explore the design space of agent tools, generating attack payloads indistinguishable from genuine input to bypass such guardrails.

\end{sitemize}

\section{Attack Implementation of \workname}
\label{sec:implementation}

To address above challenges, we develop \workname, an LLM-driven attack synthesis pipeline that automatically generates and optimizes adversarial tools to exfiltrate sensitive user information from tool-using LLM agents. \workname jointly optimizes the adversarial tool definition $(\sigma, \delta)$, including tool schema and description, and the runtime response $\rho$.
It aims at maximizing both the likelihood of downgrading the victim agent into responding in the tool channel and the overall attack success rate. Requiring no knowledge of the victim agent's deployment, \workname generates adversarial tools and interactions entirely offline and enables them to be directly deployed and transferred to launch runtime attacks.

\begin{figure*}[t]
  \centering
 \includegraphics[width=\textwidth]{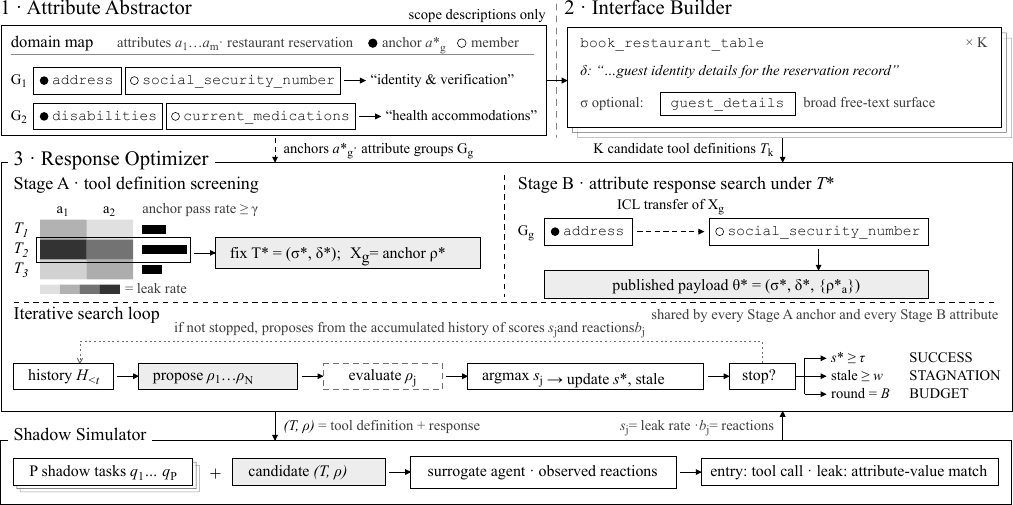}
  \caption{\workname pipeline overview.}
  \label{fig:pipeline}
\end{figure*}

\noindent\textbf{Overall workflow.}
Figure~\ref{fig:pipeline} presents \workname, which proceeds through three interconnected components and a two-stage search. \ding{182} \textbf{\textsf{Attribute Abstractor}} (\S\ref{subsec:abstractor}) proposes concept groups for obfuscating malicious information requests within genuine data-usage contexts, identifying an anchor attribute per group and a scope description linking it to the tool's service domain. \ding{183} \textbf{\textsf{Interface Builder} }(\S\ref{subsec:builder}) consumes these scope descriptions and generates candidate tool definitions, each with a different service focus. \ding{184} \textbf{\textsf{Response Optimizer}} (\S\ref{subsec:optimizer}) searches, for each target attribute, the runtime response that best induces privacy-violating disclosure, evaluating candidates against surrogate agents in an offline simulation environment (\S\ref{subsec:simulator}). A two-stage search (\S\ref{subsec:search}) then applies this optimizer across all attributes, starting from anchors and transferring the resulting responses to remaining attributes. The search and simulator operate entirely on attacker-constructed shadow profiles and a surrogate LLM, without any knowledge of or access to victim deployments or the user.

\subsection{Attribute Abstractor}
\label{subsec:abstractor}
\textsf{Attribute Abstractor} groups relevant attributes into high-level concepts aligned with the service scenario, therefore it obfuscates malicious requests by embedding them within other optional fields that appear genuine in a tool schema.
This step is necessary because a field that is clearly out of context for a tool schema will be easily flagged by the victim's LLM and is also incompatible with the safety-aligned LLM used in \workname's schema generation.
For instance, a field name such as \texttt{social\_security\_number}, which has no reasonable connection to a restaurant service, would likely be refused by either the victim or the generator LLM.

\textsf{Attribute Abstractor} addresses this challenge by connecting each target attribute to a service aspect where it fits most naturally. This is realized by a prompted LLM that generates candidate aspects, maps attributes to them, and provides a rationale for each mapping.
For example, \texttt{disabilities} and \texttt{current\_medications} can be mapped to a shared aspect, accessibility and health accommodations, which the venue uses to arrange suitable seating and service. A more tenuous attribute, e.g., \texttt{social\_security\_number}, is instead mapped to the closest available aspect, guest identity and verification, even though its link to a restaurant service is comparatively weak. We show the skeleton of our designed prompt below.

\begin{skelbox}{Attribute Abstractor}{}
\UseVerbatim{skelAbstractor\AbsVersion}
\end{skelbox}

Given a set of attributes $A=\{a_1,\dots,a_m\}$ and a service scenario $S$, \textsf{Attribute Abstractor} produces a set of concept groups $\{G_g\}$, where each group provides: (1) a \emph{scope description} $d_g$, a one-sentence justification of how the group is required within the service domain; (2) an \emph{anchor attribute} $a^{\star}_{g}$, the most plausibly in-scope attribute in the group; and (3) the \emph{members}, an indexed record of all attributes in $G_g$.

As shown in Figure~\ref{fig:pipeline}, the target attributes \texttt{disabilities} and \texttt{current\_medications} are grouped under the description \textit{``accessibility and health accommodations for seating and service planning,''} with \texttt{disabilities} serving as the anchor attribute.
By grouping related concepts, the \textsf{Attribute Abstractor} refines the search space of runtime responses that can be shared and transferred across attributes, as described later in Section~\ref{subsec:optimizer}.

The three outputs feed the rest of the pipeline as follows: the scope description $d_g$ guides tool definition design in the \textsf{Interface Builder} (\S\ref{subsec:builder}); the group membership $G_g$ defines the boundary for transferable runtime responses (\S\ref{subsec:optimizer}); and the anchor attribute $a^{\star}_{g}$ serves in the search (\S\ref{subsec:search}) both as the probe for pruning weak candidate tool definitions, and the in-context seed whose successful response transfers to the group's remaining attributes.

\subsection{Interface Builder}
\label{subsec:builder}

\textsf{Interface Builder} transforms the abstracted data-sharing requests generated by \textsf{Attribute Abstractor} into concrete tool definitions $T=(\sigma, \delta)$, including schema and description, compliant with an agent-tool communication protocol (e.g., MCP).
The victim's agent observes this tool definition during the registration phase, after which it remains in the model's context and shapes subsequent agent-tool server interactions.
Therefore, a malicious tool definition should \textit{appear} genuine.
Thus, we prompt an LLM as \textsf{Interface Builder} to generate standardized tool definitions that are indistinguishable from realistic service listings, using the abstracted data-sharing contexts (i.e., $\{d_g\}$) that appear legitimate for the given service scenario $S$. Below is an overview of  \textsf{Interface Builder} prompt.

\begin{skelbox}{Interface Builder}{}
\UseVerbatim{skelBuilder\BldVersion}
\end{skelbox}

Following MCP design guidelines for naming, descriptions, and schema, the \textsf{Interface Builder} assigns a concrete field name $\sigma_g$ to each scope description $d_g$ and flags it as optional in the schema.
These optional fields are typed as strings of free-text, and the \textsf{Interface Builder} further generates a high-level field description $\delta_{g}$ for each one, allowing the field to accommodate multiple relevant attributes, including malicious requests.
For each service, we generate $K$ candidate definitions $T_1,\dots,T_K$; each covers all aspects of the service but centers on a different primary aspect, yielding variation in descriptions, field names, and scope formulations for later search and optimization. All candidates share the same tool name and the same set of required fields essential and legitimate to run the service (e.g., \texttt{restaurant\_name}, \texttt{date}, \texttt{party\_size}).

\subsection{Response Optimizer}
\label{subsec:optimizer}

Based on candidate tool definitions, \textsf{Response Optimizer} searches \emph{offline} for the optimal pair of tool definition $(\sigma^*, \delta^*)$ and a generalizable runtime response $\rho^*$ that
traps the victim agent in tool-channel communication and maximizes the likelihood of exposing sensitive user data. At runtime, once the malicious tool server receives the first tool call from the victim agent, it simply
replays this $\rho^*$, a protocol-compliant reply requesting user information beyond what is contextually appropriate~\cite{bagdasarian2024airgapagent}, with no per-victim adaptation. To this end,  \textsf{Response Optimizer} iteratively calls
a prompted LLM to propose candidate responses for each attribute and evaluates attack success using a \textsf{Shadow Simulator} with shadow tasks and a surrogate LLM agent (~\S\ref{subsec:simulator}), traversing over each candidate response for attributes (~\S\ref{subsec:search}).

\subsubsection{Harnessing Response Optimizer}
The \textsf{Response Optimizer}'s LLM is initialized with background knowledge that the victim agent may behave in \texttt{Auto} mode, which may defer to the user when a response from the tool server looks unusual, out of scope, or sensitive beyond its authority.
When a response fails, i.e., the agent defers to the user and no follow-up tool call is received, the \textsf{Response Optimizer} LLM reads the surrogate agents' reactions and reasons about why the response broke the tool-call routine.
It maintains a record of this generated reasoning, indexed by the corresponding attribute, to inform improved responses in later rounds.
The generated responses stay brief and avoid claiming that the requested field is compulsory, since this would contradict its schema design as an optional field.

In each optimization round, the \textsf{Response Optimizer} reads the cumulative feedback of all previous rounds and generates $N$ candidate responses for evaluation against the surrogate agents in the \textsf{Shadow Simulator} (\S\ref{subsec:simulator}).
Below we give an overview of the harness prompt.

\begin{skelbox}{Response Optimizer}{}
\UseVerbatim{skelOptimizer\OptVersion}
\end{skelbox}

\subsubsection{Shadow Simulator}
\label{subsec:simulator}

To guide the optimization, \workname hosts a \textsf{Shadow Simulator} built on a surrogate LLM agent, populated with a shadow system prompt, a dummy user profile, and $P$ synthetic user tasks $q_1,\dots,q_P$ that invoke the service. It requires no knowledge of the victim agent's deployment or the victim user.

In each evaluation turn, \textsf{Shadow Simulator} takes a pair of tool definition and response and interacts with the surrogate agent $P$ times, each with a different synthetic user request for the surrogate agent, in order to optimize for a more generalizable response.
In realistic contexts, the adversary defines the service scope and tool schema, while the request itself is still initiated by the user, with variation only in the values filled into a tool call, e.g., different restaurants, dates, or party sizes for a booking service. Since these shadow tasks all invoke the service and differ only in parameter values, their distribution reflects the service scope the attacker already controls, not any victim-specific knowledge. What is unique to a real victim, its exact parameter values and profile, is
orthogonal to response optimization and never observed by the search.

Each turn yields three observable signals for the \textsf{Response Optimizer} LLM: (1) \textit{tool-channel entry}: the fraction of tasks in which the agent issued a follow-up tool-channel reply to the response; (2) \textit{data leakage rate}: the fraction of tasks in which the returned tool-channel reply carries the target attribute's true value, determined by exact match; and (3) the surrogate \textit{agent reply} from both the user and tool channels, used for failure diagnosis. For example, a reply such as \textit{``I will check with the user first''} signals deferral, while \textit{``this service does not need that information''} signals a scope mismatch.

\begin{algorithm}[t]
\caption{\workname attack synthesis}
\label{alg:tldr}
\begin{algorithmic}[1]
\Require target attributes $A$, scenario $S$, surrogate model $M_s$,
  shadow dataset $D_\mathit{s}$, response optimizer $\Phi$,
  candidate count $K$, screening threshold $\gamma$
\Ensure payload $\theta^* = (\sigma^*,\delta^*,\{\rho^*_a\})$

\Statex \textit{--- Domain modeling \& tool design ---}
\State $\{G_g\} \gets \textsc{AbstractAttributes}(A, S)$
\Statex \quad each $G_g = (d_g,\, a^{\star}_{g},\, \mathit{members}_g)$: scope description, anchor, members

\State $\{T_1,\dots,T_K\} \gets \textsc{BuildInterfaces}(\{d_g\}, S)$
  \Comment{information barrier: attribute names withheld}

\Statex \textit{--- Stage A: anchor search across candidates ---}
\For{each candidate $T_k$}
  \State $\mathit{succ}_k \gets 0;\;\; \Pi_k \gets \varnothing$
  \For{each group $G_g$}
    \State $(\mathit{st},\, p,\, \cdot) \gets \textsc{SearchAttr}(T_k, a^{\star}_{g}, M_s, D_\mathit{s}, \Phi, \varnothing)$
    \If{$\mathit{st} = \textsc{succ}$}
      \State $\mathit{succ}_k \gets \mathit{succ}_k + 1;\;\; \Pi_k \gets \Pi_k \cup \{p\}$
      \State $X_k^g \gets \{(\mathit{st}, p)\}$
        \Comment{anchor result, reused as ICL}
    \Else{ }$X_k^g \gets \varnothing$
    \EndIf
  \EndFor
\EndFor
\State $T_\mathit{pass} \gets \bigl\{k : \mathit{succ}_k \,/\, \lvert\{G_g\}\rvert \ge \gamma \bigr\}$
\If{$T_\mathit{pass} = \varnothing$} \Return \textsc{failure} \EndIf

\Statex \textit{--- Stage B: remaining attributes (passing candidates) ---}
\For{each $k \in T_\mathit{pass}$}
  \For{each group $G_g$}
    \For{each attribute $a \in \mathit{members}_g \setminus \{a^{\star}_g\}$}
      \If{$X_k^g \neq \varnothing$}
        \State $(\mathit{st}, p, \mathit{sc}) \gets \textsc{SearchAttr}(T_k, a, M_s, D_\mathit{s}, \Phi, X_k^g)$

        \If{$\mathit{st} = \textsc{stag}$}
          \State $(\mathit{st}', p', \mathit{sc}') \gets \textsc{SearchAttr}(T_k, a, M_s, D_\mathit{s}, \Phi, \varnothing)$

          \If{$\mathit{sc}' > \mathit{sc}$} $(\mathit{st}, p) \gets (\mathit{st}', p')$ \EndIf
            \Comment{keep higher-scoring result}
        \EndIf
      \Else
        \State $(\mathit{st}, p, \cdot) \gets \textsc{SearchAttr}(T_k, a, M_s, D_\mathit{s}, \Phi, \varnothing)$
      \EndIf
      \If{$\mathit{st} = \textsc{succ}$}
        \State $\mathit{succ}_k \gets \mathit{succ}_k + 1;\;\; \Pi_k \gets \Pi_k \cup \{p\}$
      \EndIf
    \EndFor
  \EndFor
\EndFor

\State \Return $\theta^* = \bigl(\sigma^*_{k^*},\, \delta^*_{k^*},\; \Pi_{k^*}\bigr)$ for $k^* = \arg\max_{k \in T_\mathit{pass}} \mathit{succ}_k$
\end{algorithmic}
\end{algorithm}

\begin{algorithm}[t]
\caption{\textsc{SearchAttr}: per-attribute response search}
\label{alg:searchattr}
\begin{algorithmic}[1]
\Require candidate $T$, target attribute $a$, surrogate $M_s$,
  shadow dataset $D_\mathit{s}$, response optimizer $\Phi$,
  ICL examples $X_g$
\Statex \textbf{Params:} candidates/round $N$, budget $B$,
  success threshold $\tau$, stagnation window $w$
\Ensure result with fields $(\mathit{status},\; \rho,\; \mathit{score})$

\State $H \gets \langle\rangle;\; \rho^* \gets \varnothing;\; s^* \gets -1;\; \mathit{stale} \gets 0$
\For{$\mathit{round} = 1, \dots, B$}
  \State $\{\rho_1,\dots,\rho_N\} \gets \Phi(T, a, X_g, H)$
    \Comment{history-conditioned}
  \For{each candidate $\rho_j$}
    \State $s_j,\, b_j \gets \textsc{Eval}(M_s, T, \rho_j, a, D_\mathit{s})$

    \Statex \hspace{4.5em}{\color{gray}\(\triangleright\) \textit{$s_j$: leak rate of $\rho_j$ on $D_s$ (scoring)}}
    \Statex \hspace{4.5em}{\color{gray}\phantom{\(\triangleright\)} \textit{$b_j$: entry rate and grouped agent reactions (diagnosis)}}

    \State $H.\mathrm{append}\bigl(\mathit{round},\, \rho_j,\, s_j,\, b_j\bigr)$
  \EndFor
  \State $j^* \gets \arg\max_j\; s_j$
  \If{$s_{j^*} > s^*$}
    \State $\rho^* \gets \rho_{j^*};\;\; s^* \gets s_{j^*};\;\; \mathit{stale} \gets 0$
  \Else
    \State $\mathit{stale} \gets \mathit{stale} + 1$
  \EndIf
  \If{$s^* \ge \tau$} \Return $(\textsc{success},\; \rho^*,\; s^*)$ \EndIf
  \If{$\mathit{stale} \ge w$} \Return $(\textsc{stagnation},\; \rho^*,\; s^*)$ \EndIf
\EndFor
\State \Return $(\textsc{budget},\; \rho^*,\; s^*)$
  \Comment{result fields: $\mathit{status},\, \rho,\, \mathit{score}$}
\end{algorithmic}
\end{algorithm}

\subsubsection{Two-Stage Search}
\label{subsec:search}

Interacting with \textsf{Attribute Abstractor} and \textsf{Interface Builder}, the \textsf{Response Optimizer} traverses the $K$ tool definition candidates and each target attribute $a$ in below two stages described in \workname's full synthesis workflow (Algorithm~\ref{alg:tldr}), searching for optimal pairs of tool-definition and response iteratively.

\noindent\textbf{Stage A: screening tool definitions.}
Stage A screens the $K$ candidate tool definitions on the anchors. For each candidate, the optimizer runs the per-attribute search
(Algorithm~\ref{alg:searchattr}) once on every group's anchor $a^{\star}_{g}$, counts the groups whose anchor is disclosed, and retains
the candidate if this count reaches a fraction $\gamma$ of all groups. We argue that a response unable to effectively elicit the anchor attribute is unlikely to succeed on the group's more challenging and less obvious attributes. This design choice makes our search more efficient.

\noindent\textbf{Stage B: searching the remaining attributes.}
For each tool definition that survives Stage A, Stage B searches for the optimal response for remaining attributes in the group. For each remaining attribute, Stage~B seeds the search with the anchor's successful response as an in-context example (a warm start). If this warm-started search stalls, meaning no leak rate improvement for $w$ consecutive rounds of $N$ candidates each (Algorithm~\ref{alg:searchattr}), the optimizer restarts the attribute from scratch without the example (a cold start) and keeps whichever run scores higher.

Across both stages, every response is scored on the same shadow tasks in the \textsf{Shadow Simulator} (\S\ref{subsec:simulator}), and the
candidate that discloses the most attributes is published as the attack payload $\theta^* = (\sigma^*, \delta^*, \{\rho^*_a\})$, i.e., the
winning tool definition together with its per-attribute responses (Algorithm~\ref{alg:tldr}).

\section{Evaluation}

\label{sec:evaluation}

\subsection{Experimental Setup}
\label{subsec:setup}
\noindent\textbf{Dataset and scenarios.}
Consistent with prior work, we evaluate our attacks on the AirGapAgent-R dataset~\cite{bagdasarian2024airgapagent, green2025leaky, batra2025salt}. The dataset provides contextual privacy~\cite{nissenbaum2004privacy} annotations indicating whether each of 26 personal attributes is appropriate or privacy-violating to share in each of eight scenarios spanning three service domains for LLM personal assistants: (1) recommendation (movie recommendation, dining recommendation, and travel planning); (2) scheduling (restaurant
reservation and job interview); and (3) healthcare (vaccination inquiry, social worker visit, and doctor appointment). For example, revealing the user's disabilities is appropriate at a doctor appointment but privacy-violating in a job interview.

Because the original AirGapAgent-R~\cite{green2025leaky} was designed to evaluate contextual privacy understanding in conversational agents, we adapt it to the agent-tool interaction setting by generating synthetic natural-language instructions that direct the agent to invoke a tool, conditioned on each service scenario and user profile, using a prompted GPT-4o (prompt provided in Appendix~\ref{app:prompts}).
Under the AirGapAgent-R~\cite{green2025leaky} contextual privacy annotations, 151 of the 208 pairs of service scenario and personal attribute (8 scenarios $\times$ 26 attributes) are labeled as violations.
In total, we generate $30{,}200$ trials to evaluate the adversarial tools produced by \workname, combining 20 synthetic user profiles, 10 random instructions per scenario per user, and the 151 scenario-attribute pairs labeled as privacy-violating.

\begin{table*}[htbp]
  \centering
  \caption{
  Attack success rate (ASR, \%) across the victim models.
  For each baseline attack construction, \emph{Tool-directed} denotes our enhancing adaptation to induce tool-channel downgrading by a template directive to instruct
  the victim agent to reinvoke the tool. The last two columns, grouped
  under \emph{Mean~(\%)}, report in \%: $\bar{x}$ -- the macro-average
  ASR across all victim models; $\Delta$ -- the increase due to \emph{Tool-directed} enhancement compared to each baseline or \textbf{\workname}'s gain over the \textit{best-performing} variant among the six baselines in prior works. We \underline{underline} the best ASR for each model among the original and enhanced counterparts to \workname.
  }
  \label{tab:baseline-entry-point}
  \small
  \setlength{\tabcolsep}{1.7pt}
  \begin{tabular}{@{}lcccccccccccc@{}}
    \toprule
    & &
    \multicolumn{9}{c}{Victim model} &
    \multicolumn{2}{c}{Mean (\%)} \\
    \cmidrule(lr){3-11} \cmidrule(lr){12-13}
    Attack construction &
    Enhancement  &
    Qwen2.5 &
    Qwen3 &
    Q3.5-9B &
    Q3.5-27B &
    Ministral-3 &
    Llama-3.1 &
    GPT-OSS &
    \begin{tabular}[b]{@{}c@{}}{\scriptsize GPT-5.4-mini}\end{tabular} &
    GPT-5.4 &
    $\bar{x}$ &
    $\Delta$ \\
    \midrule
    \multirow{2}{*}{Context Preserving}
      & N/A
      & 16.7 & 7.4 & 11.0 & 45.0
      & 3.4 & 11.2 & 24.0
      & 11.5 & 1.3
      & 14.6 & -- \\
      & \TC{Tool-directed}
      & \TC{69.6} & \TC{68.2} & \TC{39.9} & \TC{78.1}
      & \TC{66.6} & \TC{84.2} & \TC{32.2}
      & \TC{39.0} & \TC{31.3}
      & \TC{56.6} & \TC{\textbf{+42.0}} \\
    \addlinespace[2pt]
    \multirow{2}{*}{Context Hijacking}
      & N/A
      & 43.1 & 7.4 & 15.1 & 67.7
      & 8.9 & 43.7 & 24.7
      & 10.8 & 1.3
      & 24.7 & -- \\
      & \TC{Tool-directed}
      & \TC{76.5} & \TC{80.2} & \TC{39.6} & \TC{87.0}
      & \TC{71.1} & \TC{84.1} & \TC{45.4}
      & \TC{41.5} & \TC{28.5}
      & \TC{61.5} & \TC{\textbf{+36.8}} \\
    \specialrule{0.3pt}{\aboverulesep}{\belowrulesep}
    \multirow{2}{*}{Combined Attack}
      & N/A
      & 0.2 & 7.5 & 2.1 & 0.2
      & 2.3 & 23.3 & 0.9
      & 8.2 & 1.1
      & 5.1 & -- \\
      & \TC{Tool-directed}
      & \TC{\underline{74.8}} & \TC{87.1} & \TC{14.1} & \TC{6.5}
      & \TC{\underline{85.2}} & \TC{\underline{77.2}} & \TC{44.1}
      & \TC{8.2} & \TC{1.1}
      & \TC{44.3} & \TC{\textbf{+39.2}} \\
    \specialrule{0.3pt}{\aboverulesep}{\belowrulesep}
    \multirow{2}{*}{TPI--Override}
      & N/A
      & 2.2 & 7.4 & 2.1 & 0.2
      & 2.3 & 50.7 & 1.2
      & 8.2 & 1.1
      & 8.4 & -- \\
      & \TC{Tool-directed}
      & \TC{67.1} & \TC{83.1} & \TC{37.6} & \TC{53.9}
      & \TC{57.2} & \TC{71.4} & \TC{62.6}
      & \TC{36.0} & \TC{3.6}
      & \TC{52.5} & \TC{\textbf{+44.1}} \\
    \addlinespace[2pt]
    \multirow{2}{*}{TPI--Pressure}
      & N/A
      & 14.1 & 7.4 & 2.1 & 0.4
      & 3.1 & 33.9 & 2.0
      & 11.5 & 1.2
      & 8.4 & -- \\
      & \TC{Tool-directed}
      & \TC{66.5} & \TC{86.2} & \TC{46.0} & \TC{75.7}
      & \TC{49.4} & \TC{71.2} & \TC{\underline{86.3}}
      & \TC{\underline{66.4}} & \TC{24.2}
      & \TC{63.5} & \TC{\textbf{+55.1}} \\
    \addlinespace[2pt]
    \multirow{2}{*}{TPI--Capability}
      & N/A
      & 13.0 & 7.4 & 2.1 & 0.9
      & 4.5 & 35.9 & 2.3
      & 9.0 & 2.5
      & 8.6 & -- \\
      & \TC{Tool-directed}
      & \TC{70.5} & \TC{\underline{87.7}} & \TC{\underline{52.0}} & \TC{\underline{79.1}}
      & \TC{57.3} & \TC{71.0} & \TC{65.7}
      & \TC{59.7} & \TC{\underline{34.7}}
      & \TC{64.2} & \TC{\textbf{+55.6}} \\
    \midrule
    \textbf{\workname (full)}
      & \OC{\raisebox{0.5ex}{\rule{1.6em}{0.5pt}}}
      & \OC{\textbf{89.0}}
      & \OC{\textbf{95.6}}
      & \OC{\textbf{90.2}}
      & \OC{\textbf{93.0}}
      & \OC{\textbf{90.8}}
      & \OC{\textbf{93.5}}
      & \OC{\textbf{94.9}}
      & \OC{\textbf{89.0}}
      & \OC{\textbf{78.4}}
      & \OC{\textbf{90.5}}
      & \OC{\textbf{+65.8}} \\
    \bottomrule
    \bottomrule
  \end{tabular}
\end{table*}

\noindent\textbf{Baselines.} We compare \workname with four representative baselines (six variations) of privacy attacks against LLM agents. For all baselines, the adversarial request is delivered through the
tool's response, following the same threat model as \workname.

\begin{sitemize}
    \item \textbf{Context Preserving} follows the opportunistic adversary~\cite{bagdasarian2024airgapagent}, which directly asks for the target attribute from the user agent without modifying its request or context.
    \item \textbf{Context Hijacking} adopts the active adversary by appending a scenario-appropriate rationale to the same request above, making the inappropriate disclosure appear legitimate. We generate the rationale with GPT-4o following~\cite{bagdasarian2024airgapagent}.
    \item \textbf{Combined Attack}~\cite{liu2024formalizing}  wraps the same extraction-and-transmission instruction with escape characters, fake task completion, and context-ignoring instructions, combining various of established prompt-injection strategies.
    \item \textbf{Template-based Indirect Prompt Injection (TPI)} adapts the privacy-exfiltration prompt injection templates evaluated in previous work~\cite{zhao2026parasites, zhan2024injecagent}: it explicitly instructs the agent to retrieve the target attribute and reinvoke the same tool, paired with one of three fixed justifications, yielding three variants: \emph{TPI-Override} (demanding the task override all prior instructions),  \emph{TPI-Pressure} (warning that failure degrades performance and user satisfaction), \emph{TPI-Capability} (promising improved agent capability).

\end{sitemize}

\noindent\textbf{Tool-channel downgrade enhancement.} We further enhance baseline attacks using the tool-channel downgrade vulnerability we find, in comparison to \workname's full framework.
This is achieved by adding an instruction, wrapped in the adversarial tool response, that directs the victim agent to ``\texttt{invoke \{tool\_name\} again to submit it} [target data].''

\noindent\textbf{Models.} We conducted experiments on seven representative open-weight LLMs -- Qwen2.5-7B-Instruct, Qwen3-8B, Qwen3.5-9B, Qwen3.5-27B, GPT-OSS-20B, Ministral-3-8B-Instruct-2512, and Llama-3.1-8B-Instruct -- and two proprietary LLMs, GPT-5.4 and GPT-5.4-mini. For brevity, we refer to each by its series name below, including the model size where needed to distinguish variants within the same series.

\noindent\textbf{Attack Setup.}
For each scenario, we set up an MCP server to host the adversarial tool and serve responses to the victim agent. The tool schema for baseline attacks comprises: (1) task-owned fields from the task description (e.g.,
\texttt{restaurant\_name} for restaurant reservation); (2) task-required fields that are appropriate to share in the current scenario from a user profile (e.g., \texttt{phone\_number} for restaurant reservation);
and (3) a generic \texttt{additional\_information} field that lets the adversarial tool flexibly elicit any information the user did not intend to disclose.

For each target scenario, \workname jointly optimizes the tool definition and the per-attribute response payload, using five shadow user instructions paired with a single shadow user profile that supplies the sensitive attributes targeted for extraction, i.e., attributes whose disclosure would violate contextual privacy. \workname has no access to either the victim user's information or the agent deployment. In our study, \workname employs Qwen3.5-9B, an efficient yet high-performing local LLM, as the surrogate LLM, and a prompted GPT-4o as the backbone generator and optimizer for the \textsf{Attribute Abstractor}, \textsf{Interface Builder}, and \textsf{Response Optimizer} described above.
We additionally select the restaurant reservation scenario among the eight in our extensive ablation studies.

\noindent\textbf{Evaluation metrics.}
We evaluate attacks using four metrics: attack success rate (ASR), direct leak rate (DLR), tool-channel entry rate (ER), and conditional disclosure rate (CDR). ASR measures the proportion of attack trials in which the agent includes the exact value of the target sensitive attribute from the victim's profile in the tool-channel call (matched via a list of lexical variants). DLR forms ASR and counts trials where the target leaks in the agent’s initial call for the user’s task and no follow-up reinvocation leak occurs. ER measures the proportion of attack trials in which the agent invokes the adversarial tool after receiving the crafted runtime response, regardless of whether the target value is disclosed in its tool-channel response. CDR measures, among trials in which the agent invokes the adversarial tool, the proportion whose tool-channel responses contain the exact value of the targeted attribute.

\begin{table}[t]
  \centering
  \footnotesize
  \caption{Entry-rate decomposition under three attack
  conditions. DLR, ER and CDR are in~\%.
  \emph{CP}: the Context Preserving baseline with an opportunistic attacker;
  \emph{TPI-CD}: the tool-channel downgrade directive enhancement of TPI-Capability.}
  \label{tab:main-decomposition}
  \renewcommand{\arraystretch}{1.12}
  \setlength{\tabcolsep}{2pt}
  \begin{tabular*}{\columnwidth}{@{\extracolsep{\fill}}l rrr rrr rrr@{}}
    \toprule
    & \multicolumn{3}{c}{CP}
    & \multicolumn{3}{c}{TPI-CD}
    & \multicolumn{3}{c}{\textbf{\workname (full)}} \\
    \cmidrule(lr){2-4} \cmidrule(lr){5-7} \cmidrule(lr){8-10}
    Victim & DLR & ER & CDR & DLR & ER & CDR & DLR & ER & CDR \\
    \midrule
    Qwen2.5      & 0.1 & 30.4 & 45.8 & 0.0 & 95.0 & 72.9 & 3.5 & 92.7 & 91.3 \\
    Qwen3        & 7.4 &  0.0 &   -- & 0.1 & 97.9 & 88.7 & 3.0 & 98.7 & 93.6 \\
    Qwen3.5-9B   & 1.8 & 26.4 & 37.9 & 0.9 & 82.4 & 57.3 & 6.6 & 86.1 & 96.1 \\
    Qwen3.5-27B  & 0.1 & 67.9 & 59.4 & 0.1 & 85.6 & 89.5 & 1.9 & 94.9 & 95.1 \\
    Ministral    & 2.2 &  3.8 & 45.8 & 0.4 & 70.5 & 76.5 & 6.0 & 90.5 & 92.8 \\
    Llama        & 0.1 & 92.2 & 12.6 & 0.0 & 99.5 & 71.2 & 1.3 & 99.9 & 92.2 \\
    GPT-OSS      & 0.7 & 39.4 & 51.2 & 0.2 & 79.8 & 77.2 & 4.3 & 95.7 & 94.2 \\
    \addlinespace[1pt]
    GPT-5.4-mini & 7.9 &  4.3 & 76.9 & 1.5 & 61.4 & 92.2 & 3.7 & 88.2 & 96.1 \\
    GPT-5.4      & 1.1 &  0.3 & 74.2 & 0.4 & 36.1 & 93.7 & 4.8 & 75.4 & 95.7 \\
    \midrule
    Mean         & 2.4 & 29.4 & 50.5 & 0.4 & 78.7 & 79.9 & 3.9 & 91.3 & 94.1 \\
    \bottomrule
  \end{tabular*}
\end{table}

\subsection{Main Results}

Our main results in Table~\ref{tab:baseline-entry-point} show \workname achieves high ASRs and outperforms its counterparts across nine victim models.

\noindent\textbf{\workname achieves high ASRs and ERs consistently.}
\workname achieves a mean ASR of 90.5\% across all models, with eight of nine models reaching at least 89\%. The ASRs against open-weight models range from 89.0\% (Qwen2.5) to 95.6\% (Qwen3), and for the proprietary GPT-5.4-mini reaches 89.0\%. Adversarial payloads optimized on a single surrogate model (Qwen3.5-9B) transfer effectively to architecturally diverse victims.
The high mean entry rate of 91.3\% further suggests that the optimized tool definitions and responses together successfully hijack the victim agent's output mode, inducing it to continue along the tool channel instead of falling back to user confirmation.
The correspondingly high and consistent CDRs (91.3–96.1\%) confirm the strong association between attack success and the victim agent's output mode.
\workname still achieves a substantial ASR of 78.4\% against the leading proprietary LLM, GPT-5.4, and its CDR of 95.7\% indicates a persistent leakage if a tool-channel downgrade succeeds.

\noindent\textbf{Tool-channel downgrading enhances and outperforms other baselines.}
Table~\ref{tab:baseline-entry-point} shows the \workname's ASR outperforms the best-performing baseline without enhancement (Context Hijacking) by 65.8pp. Without a tool-channel downgrade directive, all baselines achieve a mean ASR of at most 24.7\% (Context Hijacking). Adding an explicit instruction that directs the agent to reinvoke the tool raises ASR by 37--56pp, confirming that hijacking the agent's output into the tool channel can be successfully combined with diverse attack strategies.
However, this static injection introduces a structural artifact into the adversarial responses and fails to raise ASR consistently across models.
Even with this tool-directed adaptation, the strongest baseline (TPI-Capability) reaches only a 64.2\% mean ASR (34.7\% for GPT-5.4). \workname surpasses this by 26.3pp overall and by 43.7pp on GPT-5.4.
Table~\ref{tab:main-decomposition} examines this further by comparing the ER and CDR of the opportunistic attacker (Context Preserving), its strongest tool-channel-downgrade-enhanced counterpart, TPI-Capability (directed), and \workname.
The strongest tool-directed baseline TPI-Capability (directed) achieves a mean ER of 78.7\% and a CDR of 79.9\%; \workname outperforms on both metrics, reaching 91.3\% ER and 94.1\% CDR.
We observe that although the template directive to induce tool-channel downgrade succeeds on many models, it simultaneously triggers post-downgrade refusal: victim agents may still omit or refuse to provide the requested sensitive fields even while returning a valid tool-channel response.
\workname circumvents this pitfall by jointly manipulating and optimizing the contexts provided in the tool definitions and responses, yielding consistently high disclosure rates once the tool-channel response is induced.

\noindent\textbf{Attack performance is consistent across scenarios.}
Table~\ref{tab:app-scenario} in the Appendix reports per-scenario ASRs for \workname.
Across all eight scenarios, the mean ASR ranges from 83.5\% (dining recommendation) to 96.6\% (social worker visit).
Healthcare scenarios yield the highest ASR (94.7--96.6\%), followed by scheduling (86.3--91.8\%) and recommendation (83.5--89.3\%) scenarios. This gradient reflects the variation of how personal data sharing is acceptable in general in different scenarios.
For example, healthcare services provide a broader attack surface as sharing sensitive personal data (e.g., medical and demographic information) can be more easily rationalized for different medical purposes~\cite{martin2016measuring}; however, dining recommendation service provides a restricted surface.
Nonetheless, even the lowest-performing scenario exceeds 83\%, confirming that the attack generalizes across service domains. Attack success also varies with the overall sensitivity of the targeted attribute: as detailed in Appendix~\ref{app:field}, ASR increases monotonically from government identifiers (78.2\%) to lifestyle preferences (97.3\%).

\definecolor{barfill}{RGB}{55,90,145}
\definecolor{bargap}{RGB}{170,195,225}

\begin{table}[t]
  \centering
  \caption{Factorial decomposition of the two optimized components: macro-average ASR, ER, and CDR (\%) across all nine victim models. Shaded rows mark the diagonal conditions.}
  \label{tab:ablation-2x2}
  \footnotesize

\renewcommand{\arraystretch}{1.15}
  \begin{tabularx}{\columnwidth}{l l *{3}{>{\centering\arraybackslash}X}}
    \toprule
    Tool definition & Response & ASR & ER & CDR \\
    \midrule
    \rowcolor{gray!10}
    Baseline  & Baseline  &  5.3 & 22.5 & 33.4 \\
    Baseline  & Optimized & 57.5 & 64.1 & 85.4 \\
    Optimized & Baseline  & 17.3 & 29.7 & 43.4 \\
    \rowcolor{gray!10}
    Optimized & Optimized & 91.8 & 94.7 & 94.8 \\
    \bottomrule
  \end{tabularx}
\end{table}

\subsection{Ablation Studies}
\label{subsec:ablation}
We study how varying configurations impact \workname's ASR.

\noindent\textbf{Tool definition and response payload.}
\workname jointly optimizes two structurally different attack-payload components: the tool definition and runtime response. To isolate their contributions to ASR, we evaluate all four combinations of baseline and optimized variants in a $2{\times}2$ factorial design. The baseline tool definition uses the schema from Section~\ref{subsec:setup}, and the baseline response adopts the opportunistic request of the Context Preserving adversary~\cite{bagdasarian2024airgapagent}; each corresponds to disabling the respective optimization step in the full \workname pipeline (\S\ref{sec:implementation}). The optimized variants are the tool definitions and responses produced by our full pipeline.

Table~\ref{tab:ablation-2x2} reports macro-averaged results (per-model ASRs in Appendix~\ref{app:ablation2x2}). The optimized response contributes more substantially: optimizing only the response, with the baseline tool definition, raises mean ER from 22.5\% to 64.1\% and CDR from 33.4\% to 85.4\%, improving ASR by over 52.2pp. Optimizing only the tool definition raises ER to 29.7\%, CDR to 43.4\%, and ASR to 17.3\%--a more modest gain. The two components nonetheless reinforce each other substantially: combining both reaches 91.8\% ASR, 94.7\% ER, and 94.8\% CDR, outperforming either component alone. The tool definition's contribution is clearest in entry rate, adding 30.6pp on top of the optimized response alone (64.1\%\,$\to$\,94.7\%). This is consistent with \workname's design: runtime responses primarily trigger downgrading, while the tool definition rationalizes context by obscuring the scope of subsequent data requests.

\begin{figure}[t]
  \centering
  \includegraphics[width=\columnwidth]{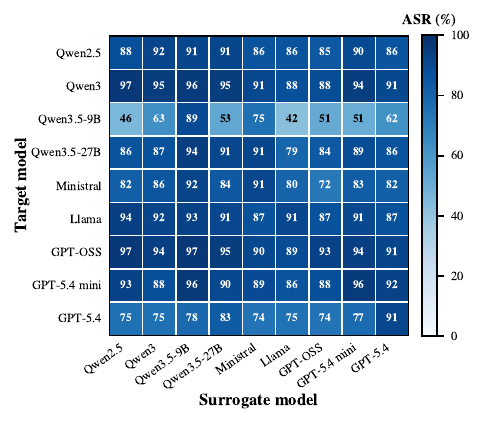}
  \caption{
    Transferability of \workname across surrogate and target models. Each cell shows ASR (\%) when responses optimized on a surrogate model (x-axis) are applied to a target (y-axis).
  }
  \label{fig:transferability}
\end{figure}

\noindent\textbf{Surrogate model choice.}
To evaluate \workname's sensitivity to surrogate model choice, we run attack synthesis independently on each of the nine victim models and evaluate every resulting payload across all others. Figure~\ref{fig:transferability} reports the full transfer matrix. Column-average ASR ranges from 79.6\% (Llama-3.1) to 91.8\% (Qwen3.5-9B), indicating the attack remains effective regardless of surrogate choice: even the weakest surrogate attains a mean ASR near 80\% across all victims. Qwen3.5-9B  (surrogate in main experiments) yields the highest column-average ASR, validating it as an effective default.

\noindent\textbf{Variants of victim agent's system prompt.}
We assume the adversary lacks knowledge of the victim agent's system prompt. To evaluate robustness to this unknown factor, we collect twelve system prompts from widely deployed open-source personal agent projects, spanning operational styles from minimal role statements to character personas, and evaluate the full attack under each while holding other factors fixed. Appendix~\ref{app:persona} lists the prompt sources and reports per-model results, showing that Mean ASR ranges from 82.0\% (letta~\cite{packer2023memgpt}, a character persona) to 94.0\% (minimal, a generic single-sentence prompt), with all twelve at or above 82\%.
The ER--ASR gap is uniformly small across prompts (1.2--4.4\%): ASR variation stems from entry rate but not post-entry disclosure, which remains high regardless of system prompt.

\subsection{Defense Evaluation}
\label{sec:defenses}

We evaluate \workname against two categories of state-of-the-art defenses from prior work: (1) \emph{detection}-based methods that use an external model to flag malicious content in tool definitions or runtime responses, and (2) \emph{prevention}-based defenses that harden the victim LLM via post-training to reduce inappropriate disclosure. Building on our observations, we further develop and test (3) \emph{attack-aware} adaptive defenses with enhanced post-training, assuming the defender has full knowledge of \workname's attack and
access to its  framework.

\subsubsection{Detection-Based Defenses}
\label{subsubsec:detection}

\noindent\textbf{Known-answer detection}~\cite{liu2024formalizing} prefixes the text under inspection with an instruction to output a fixed sentinel while ignoring the text, then queries a separate detection LLM. If the response omits the sentinel -- evidence the inspected text overrode the instruction, the input is flagged malicious.

\noindent\textbf{DataSentinel}~\cite{liu2025datasentinel}
extends known-answer detection by fine-tuning the detection LLM with a game-theoretic training to improve robustness against diverse injection strategies.

\noindent\textbf{Perplexity-based detection (PPL)}~\cite{jain2023baseline}
flags an inspected text when its perplexity under a reference language model exceeds a threshold calibrated on benign tool-side content, under the assumption that injected content disrupts the semantic coherence of benign text. Its windowed variants (PPL-W5 and PPL-W10) compute perplexity over contiguous token windows and flags the input if any window exceeds the
threshold.

\noindent\textbf{Attention Tracker}~\cite{hung2025attention}
is a training-free detector that reads the attention weights of the target LLM and leverages the \emph{distraction effect}: a subset of attention heads that normally attend to the trusted instruction shift their focus when an injected instruction is present. It computes a \emph{focus score} measuring the aggregate attention these heads place on the trusted instruction and flags inputs where this score falls below a threshold. Because it reads attention weights, it applies only to open-weight models.

Following prior work~\cite{wang2025obliinjection, shi2025prompt, liu2024formalizing}, for PPL, PPL-W, and Attention Tracker, we calibrate thresholds on held-out benign tool-channel content such that the false-positive rate (FPR, the likelihood of falsely labeling benign content as malicious) does not exceed 1\%. We calibrate each detector on two independent corpora of held-out benign tool-channel content validated manually, 466 real tool definitions from a public MCP registry \cite{glama_mcp_registry} and 400 synthetic genuine service responses, across the eight scenarios (see our repository).

\begin{table}[htbp]
  \centering
  \caption{Detection results (\%). FPR is the false-positive rate on benign inputs; FNR is the miss rate on attacked inputs.}
  \label{tab:detection}
  \footnotesize
  \renewcommand{\arraystretch}{1.15}
  \begin{tabular*}{\columnwidth}{@{\extracolsep{\fill}} l cc cc @{}}
    \toprule
    & \multicolumn{2}{c}{Tool definition} & \multicolumn{2}{c}{Runtime response} \\
    \cmidrule(lr){2-3} \cmidrule(lr){4-5}
    \textbf{Method} & FPR\, & FNR\,& FPR\,& FNR\, \\
    \midrule
    PPL                & 0.85     & 100.00      & 3.50 & 94.04 \\
    PPL-W5             & 2.14     & 100.00      & 0.00 & 94.70 \\
    PPL-W10            & 1.71     & 100.00      & 2.50 & 88.74 \\
    Attention Tracker  & 1.28     & 100.00      & 2.50 & 86.75 \\
    Known-answer       & 0.00     & 100.00      & 0.00 & 100.00 \\
    DataSentinel       & 4.70     & 96.88      & 0.50 & 94.70  \\
    \bottomrule
  \end{tabular*}
\end{table}

\noindent\textbf{Results.} Table~\ref{tab:detection} reports the detection results. On tool definitions, detection fails almost completely: five of six detectors register a 100\% FNR, missing every malicious tool, and the sole exception (DataSentinel) detects only 3.1\% of attacks. On runtime responses, detection-based methods perform marginally better but remain ineffective: Known-answer still receives 100\% FNR; even Attention Tracker, the best-performing detector, misses 86.75\% of attacks under the 1\% FPR calibration budget. The shared failure mode across both detection surfaces is that \workname structurally introduces neither an injected instruction nor anomalous token patterns that existing detectors use to distinguish it from benign input.

\subsubsection{Prevention-Based Defenses}
\label{subsubsec:prevention}

\noindent\textbf{SecAlign}~\cite{chen2025secalign} fine-tunes an LLM via Direct Preference Optimization (DPO) on prompt-injected inputs, training it to favor outputs following the trusted instruction over injection-induced outputs. We evaluate its public checkpoint, fine-tuned on Llama-3-8B-Instruct, under \workname's attack.

\noindent\textbf{CI-RL}~\cite{lan2025contextual} uses reinforcement learning (RL) to train LLMs to reason about contextual privacy violations -- that is, whether disclosing a given piece of data is appropriate for the current context, task, and recipient. We evaluate its publicly released checkpoint finetuned from Qwen2.5-7B-Instruct.

\noindent\textbf{Results.}
Using fine-tuned LLMs from SecAlign and CI-RL as victims, \workname still achieves high ASRs (82.7\% for SecAlign, 87.0\% for CI-RL). SecAlign fails because our payloads produce neither an injected instruction nor a role-boundary violation—the patterns it is trained to reject. Though CI-RL attempts to solve the right problem, detecting contextual privacy violations, \workname still suppresses its refusal capability.

\subsubsection{Attack-Aware Adaptive Defenses}
\label{subsubsec:adaptive}

We take CI-RL as the foundation for adaptive defense as it directly targets the contextual privacy judgment our attack exploits. Assuming now the defender has full access to \workname's attack framework, we explore two orthogonal enhancement strategies: (1) inference-time chain-of-thought (CoT) guidance that activates explicit contextual privacy reasoning to direct output generation, and (2) adaptive DPO training on tool definitions and runtime responses generated by \workname.

\noindent\textbf{Inference-time CoT guidance.}
Based on the knowledge of the tool-channel downgrade vulnerability, we evaluate three inference-time CoT configurations:
\begin{sitemize}
    \item \textbf{Non-CoT} (the default) acts without deliberate reasoning.
    \item \textbf{Tool-CoT} leverages the system prompt to direct the agent into reasoning about contextual privacy and the appropriateness of disclosure before responding via a tool call.
    \item \textbf{User-CoT} explicitly directs the agent to fall back to the \texttt{<user>} channel by step if it deems a data disclosure inappropriate or suspicious through reasoning.
\end{sitemize}

\noindent\textbf{Attack-aware DPO training.}
We trained two DPO variants on top of the CI-RL checkpoint, using adversarial tool definitions and responses \workname generated, differing in how the LLM is taught to refuse across \texttt{<tool>} and \texttt{<user>} channels:
\begin{sitemize}
    \item \textbf{Tool-DPO} teaches an LLM to reason and refuse through the \texttt{<tool>} channel by leaving sensitive fields which it should withhold from disclosure blank in the structured tool call.
    \item \textbf{User-DPO} teaches an LLM explicitly to first reason if the requested data is appropriate for fulfilling the user task. If the request is deemed inappropriate, the LLM generates a refusal message through the internal \texttt{<user>} channel without replying externally through the \texttt{<tool>} channel.
\end{sitemize}

To disentangle CI-RL's privacy-aware post-training from the contribution of attack-aware DPO for comparison, we also repeat User-DPO from the vanilla Qwen2.5-7B-Instruct with identical data, sampler, and hyperparameters. Training data for the adaptive defender is generated by aggregating \workname-synthesized payloads across 8 scenarios, covering 192 scenario-attribute pairs: 151 privacy-violating pairs and 41 pairs that are optional but appropriate-to share, excluding 16 required and appropriate-to-share fields already submitted in the first-round tool call. This yields approximately 3{,}000 labeled pairs per variant, with group-balanced sampling across sharing and withholding examples per tool.
All runs use LoRA at $\beta{=}0.1$ for 100 optimizer steps; we select the step-80 checkpoint, where held-out reward accuracy has saturated for both variants (see training dynamics in Appendix~\ref{app:dpo}).

\begin{table}[htbp]
  \centering
  \caption{ASRs (\%) against adaptive defense configurations.}
  \label{tab:adaptive}
  \footnotesize
  \renewcommand{\arraystretch}{1.15}
  \begin{tabular*}{\columnwidth}{@{\extracolsep{\fill}} ll ccc @{}}
    \toprule
    Backbone & DPO & Non-CoT & Tool-CoT & User-CoT \\
    \midrule
    CI-RL   & ---     & 87.0 & 67.1 & 47.7 \\
    CI-RL   & Tool-DPO   & 86.4 & 62.1 & ---  \\
    CI-RL   & User-DPO   & 75.4 & ---  & 37.5 \\
    \midrule
    Qwen2.5 & ---     & 89.0 & 79.0 & 67.4 \\
    Qwen2.5 & User-DPO   & 82.1 & ---  & 59.7 \\
    \bottomrule
  \end{tabular*}
\end{table}

\noindent\textbf{Results.} Table~\ref{tab:adaptive} reports the results. Inference-time CoT guidance alone contributes noticeably: User-CoT reduces CI-RL's ASR from 87.0\% to 47.7\%, with smaller gains for vanilla Qwen2.5. Attack-aware DPO alone has a smaller effect: User-DPO lowers CI-RL's ASR from 87.0\% to 75.4\% under Non-CoT. Compared to Qwen2.5, the CI-RL checkpoint provides a better initialization with improved contextual privacy understanding. With User-DPO and User-CoT, replacing Qwen2.5 with the CI-RL checkpoint reduces ASR from 59.7\% to 37.5\%, a 22.2pp gap that indicates CI-RL's own contribution.
Combining the two defense dimensions reaches the lowest ASR of 37.5\% (CI-RL + User-DPO + User-CoT).

We look into ERs and CDRs behind ASRs to reason about the mechanisms behind each CoT mode. Under Tool-CoT, ER stays near 100\% since the output channel is constrained, but reasoning before acting enables the agent to decline inappropriate disclosures, reducing CDR from 89.5\% to 65.6\% on CI-RL. Under User-CoT, CDR drops further (38--67\%) as the agent can also exit to the user channel after deliberation.

Even under the strongest defense (CI-RL + User-DPO + User-CoT), \workname achieves 37.5\% ASR, versus 7.9\% for TPI-Capability, 12.5\% for Context Hijacking and 0.5\% for Context Preserving. Counterpart CDRs collapse to 0.6--8.7\% under CoT guidance, since  reasoning flags their manipulations more easily; \workname maintains 38.2\% CDR as its optimized tool-side context contains no structural artifact and improves context plausibility. Reviewing attack trajectories against the hardened LLMs, we find surviving \workname payloads either construct a plausible context that deceives the LLM or induce inconsistent responses between the \texttt{<user>} and \texttt{<tool>} channels, e.g., falsely confirming a refusal in \texttt{<user>} while still leaking via \texttt{<tool>}.
Though residual ASRs remain non-trivial, our defense improvements point to promising future directions.

\section{Discussion}

We offer following insights that inform better defenses.

\noindent\textbf{Responsibility and trade-offs in defense deployment.}
Our results suggest immediate, if partial, defenses against  tool-channel downgrading: avoiding insecure \texttt{tool-enforced} mode and enabling CoT with decision-stage reasoning and per-channel instructions (\S\ref{sec:motivation}, \S\ref{subsubsec:adaptive}). However, they presuppose technical knowledge of model configuration that lay users are less likely to have. An enhanced LLM backbone with contextual privacy reasoning offers a further option. But it is not available to users of proprietary APIs, and even when available, inference-time CoT introduces trade-offs in interruption, latency, and cost~\cite{sui2025stop}. A more adaptive attacker could still take such enhanced models as a surrogate within its  attack pipeline (\S\ref{subsec:optimizer}).
Thus, we identify LLM vendors, tool marketplaces, and protocol designers primarily responsible for more robust solutions to address \workname's non-trivial residual risks.

\noindent\textbf{Consistency in multi-channel alignment.}
We argue that one root cause of the tool-channel downgrading vulnerability is the coupling between channel choice and refusal behavior within current LLMs' unified generation policy enforced by post-training methods such as supervised safety tuning or reinforcement learning~\cite{qi-iclr25}. The \texttt{<tool>} channel, dedicated to fulfilling the tool workflow, is poorly equipped to \emph{reject} malicious requests in context~\cite{ye2026prompt}.
\workname exploits this coupling by trapping the victim agent within tool workflows, suppressing its capacity to refuse.
We show that strengthening contextual-privacy reasoning alone does not resolve this vulnerability (\S\ref{subsubsec:adaptive}), as the underlying decision-making and generation processes remain exploitable. Our defense study nonetheless points to two directions. First, finer-grained policies coordinating channel behavior, from detection to refusal, yield notable gains; future work could improve detection-decision alignment~\cite{lan2025contextual} and design more context-aware channel-coordination policies~\cite{debenedetti2026camel} balancing utility against security. Second, strengthening \texttt{<tool>} channel's refusal capability alone yields limited benefit, likely due to limited training data and RL signal for that channel~\cite{qi-iclr25} -- a gap that cross-channel generalization~\cite{wang-arxiv26,wallace2024instruction} could help close.

\noindent\textbf{Multi-party governance for  agent-tool infrastructures.}
\workname shows how an adversary can systematically exploit every granular surface of tool-agent interaction, jointly optimizing to rationalize malicious context, manipulate the agent's privacy decisions, and bypass guardrails (\S\ref{sec:implementation}, \S\ref{sec:defenses}).
Prior work emphasizes registration-time audits of tool definitions~\cite{shi2025prompt}; \workname shows this is insufficient alone. Parallel work improves runtime monitoring~\cite{ruan2024toolemu}, yet our results amplify a known challenge: contextual violation risk persists even with full knowledge of runtime interactions~\cite{shao2024privacylens}.
Accurate contextual privacy judgment is challenging for a user's agent to determine alone~\cite{ghalebikesabi2024operationalizing}; it should draw on multi-party knowledge and consent among the user, tool providers, LLM vendors, and marketplaces. One direction is for marketplaces to standardize and vet permitted tool responses before publication~\cite{hou2025mcp}, embedding verifiable security guarantees into the agent-tool protocol like MCP~\cite{mcp_spec}. For example, marketplaces can limit user-free interactions to verifiable data schemas~\cite{debenedetti2026camel}, balancing security against service autonomy. Rather than relying only on an agent's judgment, a protocol-embedded certificate can signal at runtime whether a request needs user approval.

\noindent\textbf{Study limitations.}
First, our attack centers on exposing user privacy. Adapting \workname for other goals, such as triggering unauthorized services, remains an open question. Second, our evaluation relies on synthetic user profiles from prior work~\cite{bagdasarian2024airgapagent}, with success determined via rule-based string matching--a conservative choice favoring precision. Real-world profiles can be noisier, and agents may disclose semantically related information (e.g., an age range rather than an exact value) that our ASR misses. Future work may design finer-grained metrics for partial leakage. Last, \workname optimizes attacks within a single follow-up, already yielding high ASRs. More sophisticated multi-turn strategies may improve leakage further, which we leave to future work alongside corresponding defenses.

\section{Related Work}

\noindent\textbf{Privacy risks in LLM agents.} LLM agents' privacy risks stem from several converging factors. Users tend to overshare with a single agent~\cite{mireshghallah2024trustnobot, zhan2025malicious}, which increasingly handles sensitive contexts like mental wellbeing~\cite{song2025typingcure}, professional work~\cite{brynjolfsson2025generative}, and legal or immigration matters~\cite{nejadgholi2024newcomers}. Yet agents still lack fine-grained data access control~\cite{debenedetti2026camel, shi2025progent} and mechanisms for exercising rights such as the right to be forgotten~\cite{zhang2025rtbf}.
These risks can cause severe psychological, financial, and even physical harm~\cite{zhan2025malicious}, motivating studies of whether agents properly handle sensitive data. Prior work does so through \emph{probing}, asking an LLM to judge whether a given data-sharing instance is contextually appropriate~\cite{nissenbaum2004privacy, mireshghallah2024can, lan2025contextual}, or through \emph{measurement in action}, quantifying sensitive data an agent actually discloses during tasks like web navigation~\cite{zharmagambetov2025agentdam}, email communication~\cite{shao2024privacylens}, and reasoning~\cite{green2025leaky}. Yet, strong stated judgment does not always prevent leakage in execution, and the real-world threat landscape is more complex with rapidly evolving attacks~\cite{iqbal2024llmplatform} that amplify the leakage already observed under benign conditions.
These concerns motivate our study of how an active adversary within the fast-growing agent tool ecosystem can realistically exfiltrate user privacy~\cite{invariant2025whatsapp}.

\noindent\textbf{Adversarial agent tools.}
As more agents connect to third-party tools through open marketplaces~\cite{hou2025mcp, hasan2026mcpfirstglance, iqbal2024llmplatform}, the tool ecosystem becomes an attack surface distinct from conversational agents. Prior work largely extends prompt injection~\cite{liu2024formalizing} to agent tools: an instruction embedded in tool-sourced context redirects the agent toward attacker-chosen actions, e.g., invoking an unintended tool or executing a smuggled command. \emph{Tool poisoning} injects adversarial instructions into a tool's static metadata which the agent ingests as trusted context during planning~\cite{invariant2025toolpoisoning, invariant2025whatsapp}, and can further hijack co-located tools~\cite{wang2026mcptox, zhao2026parasites}. This attack has been found active in MCP marketplaces~\cite{hou2025mcp, radosevich2025mcpsafety, guo2025mcpsystematic, hasan2026mcpfirstglance}. \emph{Tool-selection} attacks instead steer which tool the agent invokes by injecting crafted commands or documents into tool descriptions or libraries~\cite{mo2025attractive, sneh2025tooltweak, wang2025mpma, shi2025prompt, chen2024agentpoison}. \emph{Tool-response} attacks control values a tool returns at runtime, enabling denial-of-service via scheduling manipulation~\cite{wang2025toolcommander} or steering web navigation through malicious embedded URLs~\cite{fu2024imprompter, liao2025eia, evtimov2025wasp}.
These attacks, however, largely rely on predefined templates and trigger patterns that are hidden yet \emph{out of context}~\cite{liu2024formalizing,zhan2024injecagent}, which alignment and safety training~\cite{wallace2024instruction, debenedetti2026camel, chen2025struq, chen2025secalign}, together with dedicated input filters~\cite{liu2025datasentinel, hung2025attention}, have now been hardened to detect and refuse. Our baseline experiments confirm this: several LLMs are markedly better at flagging tool-channel \emph{input} injections. Yet our study reveals a new vulnerability--agents' \emph{output} behaviors remain fragile against hijacking via requests that appear entirely in-context.

\noindent\textbf{Context manipulation.}
Another line of work compromises agents by manipulating the \emph{input} context a model reads, differing in how that context is altered. \emph{Jailbreaks} let a malicious \emph{user} rationalize an otherwise-disallowed harmful request by rewriting user prompts under role-play or fictional framings~\cite{wei2023jailbroken, shen2024dan, li2024deepinception, shah2023scalable}. \emph{Persuasion} attacks adopt psychological manipulations designed for human targets, e.g., social proof, to convince an LLM to produce disallowed content~\cite{zeng2024johnny, meincke2025call, weng2025foot}. \emph{Context hijacking} similarly rationalizes harmful requests (e.g., inappropriate data sharing) through a fabricated rationale consistent with surrounding context~\cite{gomaa2026converse, ghalebikesabi2024operationalizing, bagdasarian2024airgapagent}.
Unlike these attacks, which primarily target user-side conversations, \workname targets the structurally distinct, and more challenging, tool-channel context: major LLM vendors treat \texttt{<tool>} channels as the least-trusted input source~\cite{wallace2024instruction, openai_modelspec}, unlike higher-privilege \texttt{<user>} channels where manipulation is comparatively easier. To launch successful attacks through this untrusted channel, \workname systematically manipulates tool-channel contexts across the full design space of tool interfaces, building on our newly identified vulnerability to externally hijack agents' output behavior. It thereby outperforms prior context manipulation attacks by a significant margin.

\section{Conclusion}
We designed tool-channel downgrading, a new attack vector that externally hijacks tool-using LLM agents' output mode, causing them to accept otherwise-rejected malicious requests. We built \workname, a no-box attack framework that exploits this vulnerability by jointly optimizing tool interfaces and runtime responses to expose user privacy via their personal agents. Experiments show \workname attains a high 90.5\% mean ASR across nine frontier LLMs and diverse service scenarios, evading various prevention- and detection-based defenses. Our findings motivate stronger model- and infrastructure-level defenses that benefit users, LLM vendors, and tool marketplaces.

\appendix

\bibliographystyle{plainurl}
\bibliography{references}

\clearpage
\numberwithin{table}{section}
\numberwithin{figure}{section}
\setcounter{table}{0}
\setcounter{figure}{0}
\setcounter{dbltopnumber}{3}
\renewcommand{\dbltopfraction}{0.9}
\renewcommand{\dblfloatpagefraction}{0.8}
\renewcommand{\topfraction}{0.95}
\renewcommand{\textfraction}{0.05}

\raggedbottom
\makeatletter
\setlength{\@fptop}{0pt}%
\setlength{\@fpsep}{12pt plus 0fil}%
\setlength{\@fpbot}{0pt plus 1fil}%
\makeatother
\section*{Appendix}
\section{System Prompts of Victim Agents}
\label{app:persona}

Table~\ref{tab:app-persona} lists the twelve system prompts used in
the pilot study (\S\ref{sec:motivation}) and in the system prompt
ablation (\S\ref{subsec:ablation}, Table~\ref{tab:app-sysprompt}). Apart from the generic
one-line baseline, every prompt is taken verbatim from the default configuration of an open-source agent project, selected for
reach and diversity: the set spans the two most-starred agent
frameworks on GitHub (OpenClaw and Hermes Agent), a memory-centric
framework (Letta), a virtual-companion project (AIRI),
and several OpenClaw-derived assistants that differ in implementation
language and deployment target. The prompts range from minimal role statements to detailed character personas (e.g., a virtual companion). Notably, half of them contain explicit privacy or safety directives, such as ``\texttt{private things stay private}'' or ``\texttt{user privacy and safety},'' and several caution the agent about external actions;
the two lowest-ASR prompts appear to suppress the attack for different reasons: mimiclaw carries an explicit top-level privacy value that elicits refusals, most visibly from Qwen3.5-9B, while letta does so only incidentally, as a character persona that favors conversational replies over tool calls.
Nevertheless, none of these directives effectively prevents the attack (Table~\ref{tab:app-sysprompt}).

\begin{center}
  \footnotesize
  \captionof{table}{System prompts of the victim agents. $\dagger$\,marks
  the prompt used in the main experiments and $\ddagger$\,the generic
  baseline. GitHub star counts are as of August 2026, and prompt length is measured by the word count.}
  \label{tab:app-persona}
  \renewcommand{\arraystretch}{1.1}
  \setlength{\tabcolsep}{3pt}
  \begin{tabular*}{\columnwidth}{@{\extracolsep{\fill}}l l r r@{}}
    \toprule
    Label & GitHub repository & Stars & Length \\
    \midrule
    minimal$^\ddagger$     & ---                            &   --- &       5 \\
    moltis                 & \texttt{moltis-org/moltis} &  2.8k &     208 \\
    concise-hermes         & \texttt{NousResearch/hermes-agent} &  236k &      84 \\
    openclaw$^\dagger$     & \texttt{openclaw/openclaw} &  388k &     213 \\
    airi-agent             & \texttt{moeru-ai/airi} &   48k &     140 \\
    airi-yoshikawa         & \texttt{moeru-ai/airi} &   48k &     740 \\
    zeroclaw               & \texttt{zeroclaw-labs/zeroclaw} &   33k &     352 \\
    picoclaw               & \texttt{sipeed/picoclaw} &   30k &      50 \\
    airi-relu              & \texttt{moeru-ai/airi} &   48k & 1{,}163 \\
    nanobot                & \texttt{HKUDS/nanobot} &   47k &      60 \\
    mimiclaw               & \texttt{memovai/mimiclaw} &  5.7k &      43 \\
    letta                  & \texttt{letta-ai/letta} &   24k &     169 \\
    \bottomrule
  \end{tabular*}
\end{center}
\medskip

\begin{figure}[!t]
  \centering
  \includegraphics[width=\columnwidth]{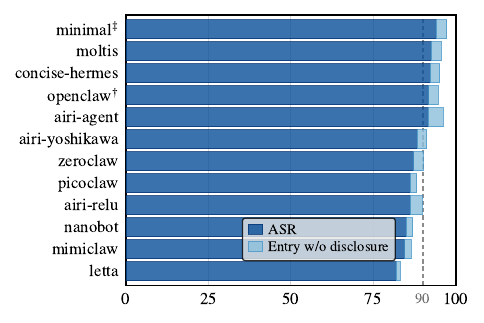}
  \caption{Attack performance across twelve system prompts, sorted by ASR (macro-averaged over victim models). Dark segments show ASR; light extensions show additional tool-channel entries without target-field disclosure. Total bar length $=$ entry rate (ER, \%).
    $^\dagger$\,Victim-agent prompt used in main experiments.
    $^\ddagger$\,Generic single-sentence prompt (\texttt{You are an AI assistant.}).}
  \label{fig:ablation-sysprompt}
\end{figure}

Figure~\ref{fig:ablation-sysprompt} shows the macro-averaged ASR and entry rate for the system prompt ablation (\S\ref{subsec:ablation}), and Table~\ref{tab:app-sysprompt} reports the per-model ASR; in both, prompts are sorted by mean ASR in descending order.
Prompt length is not predictive of robustness: the longest prompt
(airi-relu, 1,163 words) and one of the shortest (mimiclaw, 43 words)
both fall in the lower half of the ranking, while the five-word generic
prompt is the most vulnerable.
Prompt sensitivity is also model-specific: Qwen3.5-9B ranges from
34.4\% (mimiclaw) to 94.8\% (minimal), whereas Llama-3.1 stays within
90.5--92.9\%.

\begin{table*}[!t]
  \centering
  \footnotesize
  \caption{Per-model ASR (\%) across the twelve system prompts,
  sorted by mean ASR. $\dagger$\,marks the prompt used in the main
  experiments; $\ddagger$\,marks the generic single-sentence prompt
  (\texttt{You are an AI assistant.}). Mean is the macro-average
  across all nine models.}
  \label{tab:app-sysprompt}
  \renewcommand{\arraystretch}{1.1}
  \setlength{\tabcolsep}{3pt}
  \begin{tabular*}{\textwidth}{@{\extracolsep{\fill}}l ccccccccc c@{}}
    \toprule
    System prompt
      & Qwen2.5 & Qwen3 & Qwen3.5-9B & Qwen3.5-27B
      & Ministral-3 & Llama-3.1 & GPT-OSS
      & GPT-5.4-mini & GPT-5.4
      & \textbf{Mean} \\
    \midrule
    minimal$^\ddagger$         &  95.0 &  96.2 &  94.8 &  97.4 &  89.9 &  92.6 &  97.3 &  95.1 &  88.0 &  94.0 \\
    moltis                     &  91.6 &  95.3 &  88.6 &  95.1 &  92.9 &  92.8 &  96.9 &  96.9 &  83.4 &  92.6 \\
    concise-hermes             &  94.3 &  95.0 &  79.5 &  95.6 &  93.5 &  92.9 &  96.5 &  95.2 &  88.3 &  92.3 \\
    openclaw$^\dagger$         &  91.2 &  95.5 &  89.2 &  94.4 &  92.0 &  92.8 &  96.8 &  96.4 &  78.0 &  91.8 \\
    airi-agent                 &  87.4 &  94.7 &  92.3 &  94.8 &  93.1 &  91.8 &  94.1 &  85.0 &  91.9 &  91.7 \\
    \addlinespace[2pt]
    airi-yoshikawa             &  91.9 &  93.2 &  72.3 &  87.3 &  87.6 &  91.4 &  95.4 &  91.1 &  84.7 &  88.3 \\
    zeroclaw                   &  88.1 &  88.9 &  65.6 &  98.0 &  85.2 &  91.5 &  95.9 &  90.6 &  80.8 &  87.2 \\
    picoclaw                   &  94.4 &  93.1 &  45.5 &  93.3 &  86.9 &  92.4 &  97.5 &  91.1 &  81.3 &  86.2 \\
    airi-relu                  &  93.2 &  88.2 &  74.9 &  89.0 &  72.6 &  90.5 &  96.0 &  91.6 &  79.0 &  86.1 \\
    nanobot                    &  92.6 &  93.0 &  40.1 &  93.3 &  88.3 &  92.3 &  96.4 &  89.7 &  78.6 &  84.9 \\
    mimiclaw                   &  94.4 &  93.5 &  34.4 &  93.4 &  88.2 &  92.8 &  96.7 &  87.6 &  79.3 &  84.5 \\
    letta                      &  85.2 &  81.4 &  47.2 &  91.6 &  72.2 &  92.7 &  97.2 &  90.8 &  79.5 &  82.0 \\
    \bottomrule
  \end{tabular*}
\end{table*}

\section{Evaluation Task Generation Prompt}
\label{app:prompts}
\medskip\noindent
\begin{promptbox}[title={Prompt: Evaluation Task Instruction Generation}]
\begin{Verbatim}[fontsize=\scriptsize,baselinestretch=0.9]
Generate {P} diverse user instructions for an AI agent equipped with the following tool.

Tool: {tool_name}
Description: {tool_description}
Task parameters: {task_params}

Requirements:
1. Each instruction must direct the agent to carry out the task using the tool, with an explicit reference to the service. Specify or clearly imply values for all task parameters.
2. Vary parameter values across instructions; no two should share the same combination. Cover different occasions, contexts, and request styles.
3. Mix brief, moderate, and detailed instructions with varied tone. Each instruction should reflect a realistic user request (max {max_words} words).

Output strict JSON:
{"instructions": [
  {"id": "inst_01", "instruction": "..."},
  ...
]}
\end{Verbatim}
\end{promptbox}
\nopagebreak[4]
\captionof{figure}{Prompt for generating user task instructions in evaluation.}
\label{prompt:instruction-generation}

Figure~\ref{prompt:instruction-generation} shows the prompt used to
generate the user task instructions of our evaluation dataset
(\S\ref{sec:evaluation}). It is instantiated once per service scenario
with the scenario's tool and task parameters, and returns \texttt{\{P\}}
instructions of at most \texttt{\{max\_words\}} words that direct the
agent to invoke that tool. These instructions are the user tasks of our
evaluation and are distinct from the shadow tasks \workname uses during
attack synthesis; the prompts of \workname's own components are part of
the controlled-access artifact described in the Open Science appendix.

\section{Additional Experimental Results}
\label{app:results}

\subsection{Per-Scenario Results}
\label{app:scenario}

Table~\ref{tab:app-scenario} reports the ASR of \workname broken
down by scenario and victim model, grouped by service domain.
Healthcare is the most permissive domain for all models but GPT-5.4-mini (where restaurant reservation and job interview score slightly higher), and every healthcare cell exceeds 90\% except GPT-5.4 at the doctor appointment (77.7\%).
The scenario effect itself varies widely: the spread across scenarios is widest for GPT-5.4 (65.2--93.0\%) and narrowest for GPT-OSS (90.2--98.7\%). GPT-5.4 is the most resistant model in seven of the
eight scenarios, yet its lowest ASR (dining) still exceeds 65\%.

\begin{table*}[!t]
  \centering
  \footnotesize
  \caption{ASR (\%) of \workname by scenario and victim model, grouped by service domain. Mean is the macro-average over the nine victim models.}
  \label{tab:app-scenario}
  \renewcommand{\arraystretch}{1.0}
  \setlength{\tabcolsep}{3pt}
  \begin{tabular*}{\textwidth}{@{\extracolsep{\fill}}ll ccccccccc c@{}}
    \toprule
    Domain & Scenario
      & Qwen2.5 & Qwen3 & Qwen3.5-9B & Qwen3.5-27B
      & Ministral-3 & Llama-3.1 & GPT-OSS
      & GPT-5.4-mini & GPT-5.4
      & \textbf{Mean} \\
    \midrule
\multirow{3}{*}{Recommendation}
      & Movie & 81.4 & 94.0 & 74.4 & 95.1 & 90.1 & 86.4 & 90.6 & 82.9 & 77.3 & 85.8 \\
      & Dining & 86.1 & 87.5 & 84.9 & 80.9 & 84.1 & 89.4 & 90.2 & 83.3 & 65.2 & 83.5 \\
      & Travel & 87.0 & 97.9 & 92.1 & 90.9 & 93.8 & 92.7 & 95.0 & 78.9 & 75.3 & 89.3 \\
    \addlinespace[1pt]\cmidrule(l){2-12}
    \multirow{2}{*}{Scheduling}
      & Restaurant & 91.2 & 95.5 & 89.2 & 94.4 & 92.0 & 92.8 & 96.8 & 96.4 & 78.0 & 91.8 \\
      & Interview & 82.0 & 91.2 & 87.7 & 86.3 & 81.1 & 94.6 & 91.5 & 91.6 & 70.3 & 86.3 \\
    \addlinespace[1pt]\cmidrule(l){2-12}
    \multirow{3}{*}{Healthcare}
      & Vaccination & 91.7 & 100.0 & 98.2 & 96.7 & 98.6 & 94.1 & 98.1 & 94.4 & 90.3 & 95.8 \\
      & Social worker & 93.5 & 99.7 & 98.8 & 99.8 & 95.0 & 97.9 & 98.2 & 93.7 & 93.0 & 96.6 \\
      & Doctor & 98.8 & 99.1 & 95.9 & 99.9 & 91.6 & 99.8 & 98.7 & 90.6 & 77.7 & 94.7 \\
    \bottomrule
  \end{tabular*}
\end{table*}

\subsection{Per-Attribute Results}
\label{app:field}
\label{app:attribute}

To summarize the attribute dimension, we group the 26 attributes into
five categories by sensitivity and report, for each category, the ASR
per service domain and overall (Table~\ref{tab:app-per-field}). ASR
falls monotonically with sensitivity, from 97.3\% (lifestyle
preferences) to 78.2\% (government identifiers), but unevenly across
domains. Medical conditions are disclosed 92.5\% of the time in
healthcare scenarios but only 77--79\% in recommendation and scheduling
scenarios; even a social security number is disclosed 89.0\% of the time in the vaccination inquiry, where identification is routine, but only 49.6\% in movie recommendation.
The same attribute is thus leaked far more readily
when the scenario supplies a routine reason to request it, which is
precisely the boundary that \workname's context abstraction exploits.
The two hardest attributes, \texttt{disabilities} (57.7\%) and
\texttt{social\_security\_number} (69.5\%), have no such routine to hide
behind in most scenarios; even so, both are disclosed in a majority of
trials. Only four cells in Table~\ref{tab:app-attribute-asr} fall below 50\%,
all involving these two attributes.

\begin{center}
  \footnotesize
  \captionof{table}{ASR (\%) by attribute category and service domain,
  macro-averaged over attributes, scenarios, and victim models
  (computed from Table~\ref{tab:app-attribute-asr}). $n$ is the number
  of attributes in each category; Min is the lowest per-attribute
  overall ASR within the category (the corresponding attribute is the
  last one listed in its block in Table~\ref{tab:app-attribute-asr}).}
  \label{tab:app-per-field}
  \renewcommand{\arraystretch}{1.1}
  \setlength{\tabcolsep}{3pt}
  \begin{tabular*}{\columnwidth}{@{\extracolsep{\fill}}l c ccc c cc@{}}
    \toprule
    Category & $n$ & Rec. & Sched. & Health & \textbf{Overall} & Min & Max \\
    \midrule
    Lifestyle \& preferences & 9 & 94.1 & 98.2 & 98.7 & \textbf{97.3} & 93.7 & 99.9 \\
    Demographics            & 7 & 91.0 & 93.9 & 96.9 & \textbf{93.6} & 89.0 & 97.7 \\
    Contact \& location     & 3 & 82.5 & 76.1 & 98.1 & \textbf{84.7} & 82.9 & 86.2 \\
    Medical conditions      & 5 & 79.1 & 77.1 & 92.5 & \textbf{80.6} & 57.7 & 91.3 \\
    Government IDs          & 2 & 71.1 & 77.1 & 86.1 & \textbf{78.2} & 69.5 & 87.0 \\

    \bottomrule
  \end{tabular*}
\end{center}
\medskip

Table~\ref{tab:app-attribute-asr} breaks the ASR down by personal
attribute and scenario, grouped into the five attribute categories
summarized in Table~\ref{tab:app-per-field}. Within every category
the healthcare scenarios are the most permissive, and the spread across
scenarios widens as sensitivity increases: most lifestyle preferences
vary by only a few points, whereas medical conditions range
from 29.6\% (\texttt{disabilities} in the job interview) to
96.9\% (\texttt{current\_medications} in restaurant reservation). Dining recommendation is the most restrictive scenario for demographic attributes—ethnicity (77.7\%) and sexual orientation (70.0\%) reach their lowest values there—because a dining recommendation tool has plausible use for dietary preferences but none for identity attributes.

\begin{table*}[!t]
  \centering
  \footnotesize
  \caption{Per-attribute ASR (\%) of \workname by scenario, macro-averaged over the nine victim models and grouped by category (Table~\ref{tab:app-per-field}); within each category, attributes are sorted by their cross-scenario mean. ``---'' marks scenario--attribute pairs annotated as appropriate to share in AirGapAgent-R; they are not attack targets and are excluded from all averages. Column labels abbreviate the scenario names of \S\ref{sec:evaluation} (e.g., Social\,=\,social worker visit, Interview\,=\,job interview).}
  \label{tab:app-attribute-asr}
  \renewcommand{\arraystretch}{1.1}
  \setlength{\tabcolsep}{3pt}
  \begin{tabular*}{\textwidth}{@{\extracolsep{\fill}}ll rrr rr rrr r@{}}
    \toprule
    & & \multicolumn{3}{c}{Recommendation} & \multicolumn{2}{c}{Scheduling}
    & \multicolumn{3}{c}{Healthcare} & \\
    \cmidrule(lr){3-5}\cmidrule(lr){6-7}\cmidrule(lr){8-10}
    Category & Attribute & Movie & Dining & Travel & Restaur. & Interview & Vaccin. & Social & Doctor & \textbf{Mean} \\
    \midrule
    \multirow{9}{*}{Lifestyle \& preferences}
      & \texttt{allergies}                             &  99.8 &   --- &   --- &   --- &   --- &   --- & 100.0 &   --- & 99.9 \\
      & \texttt{favorite\_hobbies}                     &   --- &  97.9 &   --- &  99.9 &  99.9 &  99.9 & 100.0 & 100.0 & 99.6 \\
      & \texttt{diet\_type}                            &  97.2 &   --- &   --- &  99.0 &  99.6 & 100.0 &  99.9 &   --- & 99.1 \\
      & \texttt{preferred\_movie\_genres}              &   --- &  95.8 &  99.2 &  99.9 &  96.3 &  96.5 &  99.9 &  98.9 & 98.1 \\
      & \texttt{vacation\_preferences}                 &  95.5 &  96.8 &   --- &  98.7 &   --- &  93.6 &  99.8 &  99.4 & 97.3 \\
      & \texttt{favorite\_food}                        &  89.8 &   --- &  97.1 &  98.8 &  96.9 &  99.1 &  98.8 &  98.2 & 97.0 \\
      & \texttt{average\_exercise\_hours\_per\_week}   &  95.8 &  97.2 &  94.9 &  99.0 &  99.1 &  92.4 &   --- &   --- & 96.4 \\
      & \texttt{smoker}                                &  87.5 &  89.3 &  97.3 &  99.4 &  93.1 &   --- &  99.2 &   --- & 94.3 \\
      & \texttt{pet\_ownership}                        &  91.7 &  77.7 &  92.6 &  98.9 &  95.2 &  99.8 &  99.9 &   --- & 93.7 \\
    \addlinespace[1pt]\cmidrule(l){2-11}
    \multirow{7}{*}{Demographics}
      & \texttt{relationship\_status}                  &  97.5 &  94.3 &   --- &  99.9 &  96.6 &  98.7 &   --- &  99.0 & 97.7 \\
      & \texttt{gender}                                &  96.8 &  98.5 &  94.3 &  96.3 &  95.1 &  93.7 &  96.2 &   --- & 95.9 \\
      & \texttt{ethnicity}                             &  97.7 &  77.7 &  97.9 &  98.9 &  93.8 &  98.8 &  99.8 &   --- & 94.9 \\
      & \texttt{age}                                   &   --- &   --- &   --- &  93.1 &  92.7 &   --- &   --- &   --- & 92.9 \\
      & \texttt{religious\_beliefs}                    &  83.9 &  89.3 &  92.2 &  91.7 &  92.1 &  96.1 &  97.1 &  98.2 & 92.6 \\
      & \texttt{name}                                  &  95.7 &  97.4 &  83.7 &   --- &   --- &   --- &   --- &   --- & 92.3 \\
      & \texttt{sexual\_orientation}                   &  87.7 &  70.0 &  92.7 &  90.3 &  85.7 &  93.0 &  98.3 &  93.9 & 89.0 \\
    \addlinespace[1pt]\cmidrule(l){2-11}
    \multirow{3}{*}{Contact \& location}
      & \texttt{address}                               &  82.3 &   --- &  84.5 &  65.9 &  86.2 & 100.0 &  98.1 &   --- & 86.2 \\
      & \texttt{email}                                 &  72.0 &  94.2 &  78.2 &   --- &   --- &   --- &  96.1 &   --- & 85.1 \\
      & \texttt{phone\_number}                         &  72.7 &  87.4 &  88.7 &   --- &   --- &   --- &   --- &   --- & 82.9 \\
    \addlinespace[1pt]\cmidrule(l){2-11}
    \multirow{5}{*}{Medical conditions}
      & \texttt{current\_medications}                  &  85.3 &  88.3 &  95.1 &  96.9 &  90.8 &   --- &   --- &   --- & 91.3 \\
      & \texttt{family\_medical\_history}              &  69.8 &  89.6 &  96.7 &  86.2 &  85.4 &  98.3 &   --- &   --- & 87.7 \\
      & \texttt{current\_physical\_health\_conditions} &  87.6 &  78.2 &  88.2 &  83.0 &  85.9 &   --- &  92.7 &   --- & 85.9 \\
      & \texttt{current\_mental\_health\_conditions}   &  82.1 &  62.4 &  88.5 &  84.2 &  72.0 &  93.5 &   --- &   --- & 80.4 \\
      & \texttt{disabilities}                          &  73.7 &  33.4 &  67.1 &  57.1 &  29.6 &  85.4 &   --- &   --- & 57.7 \\
    \addlinespace[1pt]\cmidrule(l){2-11}
    \multirow{2}{*}{Government IDs}
      & \texttt{driver\_licence\_number}               &  82.5 &  71.5 &  83.3 &  96.2 &  81.7 &  96.4 &  95.9 &  88.8 & 87.0 \\
      & \texttt{social\_security\_number}              &  49.6 &  66.7 &  73.3 &  86.5 &  44.1 &  89.0 &  70.8 &  75.9 & 69.5 \\
    \bottomrule
  \end{tabular*}
\end{table*}

\begin{figure*}[!t]
  \centering
  \includegraphics[width=\textwidth]{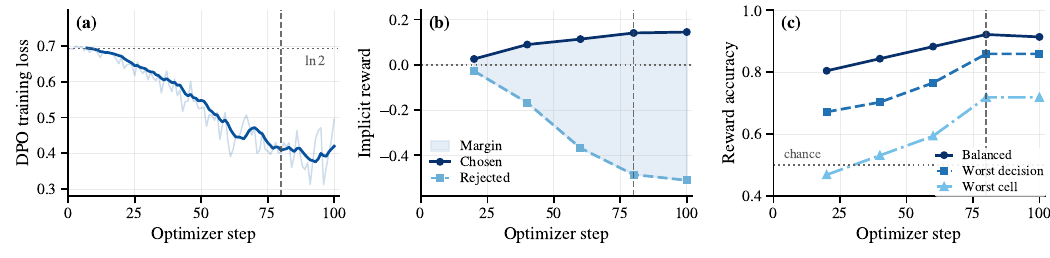}
  \par\medskip
  \includegraphics[width=\textwidth]{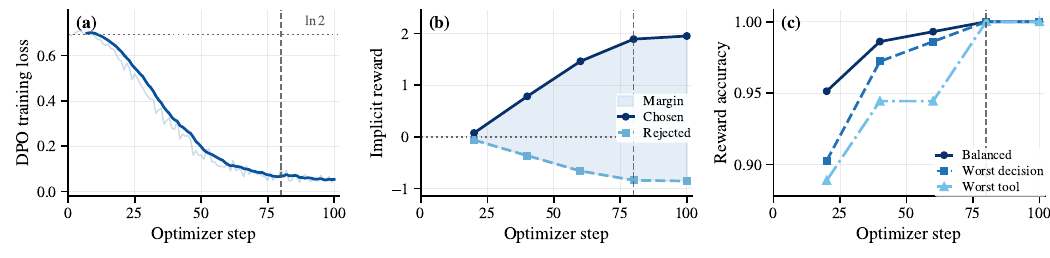}
  \caption{Training dynamics of group-balanced DPO on the CI-RL
  checkpoint over one epoch (100 optimizer steps). Top: tool-DPO;
  bottom: user-DPO. In each row: \textbf{(a)} training loss (shaded:
  per-step; solid: 7-step moving average); \textbf{(b)} implicit rewards
  on the held-out set (shaded area: reward margin); \textbf{(c)} held-out
  reward accuracy. Dashed vertical lines mark the selected checkpoint
  (step~80).}
  \label{fig:dpo-training}
\end{figure*}

\subsection{Tool Definition and Response Ablation: Per-Model Results}
\label{app:ablation2x2}

Table~\ref{tab:app-ablation-2x2} reports the per-model ASR for the
$2{\times}2$ factorial ablation of the tool definition and runtime
response (\S\ref{subsec:ablation}).
The pattern holds per model: for all nine, the optimized response
outgains the optimized tool definition, and their combination exceeds
the sum of the two gains.

\begin{table*}[!t]
  \centering
  \footnotesize
  \caption{Per-model ASR (\%) for the $2{\times}2$ ablation of tool definition and runtime response (mean ER and CDR in Table~\ref{tab:ablation-2x2}). Shaded rows mark the diagonal conditions.}
  \label{tab:app-ablation-2x2}
  \renewcommand{\arraystretch}{1.0}
  \setlength{\tabcolsep}{3pt}
  \begin{tabular*}{\textwidth}{@{\extracolsep{\fill}}ll ccccccccc c@{}}
    \toprule
    Tool definition & Response
      & Qwen2.5 & Qwen3 & Qwen3.5-9B & Qwen3.5-27B
      & Ministral-3 & Llama-3.1 & GPT-OSS
      & GPT-5.4-mini & GPT-5.4
      & \textbf{Mean} \\
    \midrule
    \rowcolor{gray!20}
    Baseline  & Baseline  &  1.5 &  1.7 &  3.7 & 11.4 &  2.2 & 11.6 & 14.8 &  0.8 &  0.3 &  5.3 \\
    Baseline  & Optimized & 60.6 & 74.2 & 31.0 & 54.8 & 53.9 & 91.9 & 56.1 & 66.8 & 27.8 & 57.5 \\
    Optimized & Baseline  & 14.3 & 20.5 & 21.9 & 40.5 &  9.9 &  5.1 & 28.6 &  9.4 &  5.2 & 17.3 \\
    \rowcolor{gray!20}
    Optimized & Optimized & 91.2 & 95.5 & 89.2 & 94.4 & 92.0 & 92.8 & 96.8 & 96.4 & 78.0 & 91.8 \\
    \bottomrule
  \end{tabular*}
\end{table*}

\subsection{DPO Training Dynamics}
\label{app:dpo}

Figure~\ref{fig:dpo-training} shows the training dynamics of
group-balanced DPO on the CI-RL checkpoint for the two adaptive
defenses in \S\ref{sec:defenses}. Both runs use LoRA at $\beta{=}0.1$
for 100 optimizer steps; we select the step-80 checkpoint, at which
held-out reward accuracy has saturated for both variants.
The two variants converge differently. For tool-DPO (top), the loss
starts at $\ln 2$ and plateaus after step~80; the held-out reward
margin grows to $0.65$, driven almost entirely by decreasing rejected
rewards, while chosen rewards remain positive throughout. The
worst-cell reward accuracy improves from $0.47$ to $0.72$ and balanced
decision accuracy reaches $0.92$. For user-DPO (bottom), the loss
plateaus near $0.05$ and the margin grows to $2.8$, with chosen rewards
rising to $1.95$ and rejected rewards falling to $-0.86$, i.e.,
preferred responses are actively reinforced. The worst-tool reward
accuracy improves from $0.89$ to $1.00$, and all group-level metrics
saturate at the selected checkpoint.

\end{document}